\documentclass[aps,prxquantum,10pt,twocolumn,footinbib,superscriptaddress,floatfix,longbibliography]{revtex4-2}
\usepackage[T1]{fontenc}
\usepackage[utf8]{inputenc}
\usepackage{amsmath,amssymb,bm,graphicx,booktabs,placeins}
\usepackage{xcolor}
\usepackage{tikz}
\usetikzlibrary{arrows.meta,positioning,fit,quantikz}
\usepackage[hyperfootnotes=false]{hyperref}
\hypersetup{colorlinks=true,linkcolor=black,citecolor=blue,urlcolor=blue}
\newcommand{\colaburlprimer}{https://colab.research.google.com/github/SamuelYueYu/partial-qec/blob/main/reproduce_vqe_logical_encoding.ipynb}
\newcommand{\colaburlcrosscheck}{https://colab.research.google.com/github/SamuelYueYu/partial-qec/blob/main/crosscheck_reduction_gate_level.ipynb}
\newcommand{\colabbutton}[2]{\href{#1}{\fcolorbox{gray}{white}{\textsf{#2}}}}
\providecommand{\ket}[1]{\lvert#1\rangle}
\providecommand{\bra}[1]{\langle#1\rvert}
\newcommand{\Tr}{\operatorname{Tr}}
\newcommand{\Var}{\operatorname{Var}}
\newcommand{\E}{\mathbb{E}}
\newcommand{\norm}[1]{\lVert#1\rVert}
\newcommand{\tht}{\boldsymbol{\theta}}
\newcommand{\lamc}{\lambda_{\mathrm{C}}}
\newcommand{\lamnc}{\lambda_{\mathrm{NC}}}
\newtheorem{proposition}{Proposition}
\makeatletter
\@ifundefined{proof}{\newenvironment{proof}{\par\noindent\textit{Proof.}}{\hfill$\square$\par}}{}
\makeatother

\begin{document}
\raggedbottom
\title{Logical Encoding, Error Mitigation, and Optimization in Variational Eigensolvers:\\
A Two-Qubit H$_2$ Case Study of the NISQ-to-Early-Fault-Tolerant Transition}
\author{Yu Gan}
\altaffiliation[These authors ]{contributed equally to this work.}
\affiliation{%
 Department of Computer Science, University of Pittsburgh, Pittsburgh, PA 15261, USA
}%

\author{Yuqing Li}
\altaffiliation[These authors ]{contributed equally to this work.}
\affiliation{%
 Department of Computer Science, University of Pittsburgh, Pittsburgh, PA 15261, USA
}%

\author{Yue Yu}
\altaffiliation[These authors ]{contributed equally to this work.}
\affiliation{School of Engineering \& Applied Sciences, Yale University, New Haven, CT 06511, USA}
\affiliation{Integrated Graduate Program in Physical and Engineering Biology, Yale University, New Haven, CT 06511, USA}
\affiliation{Department of Chemistry, Yale University, New Haven, CT 06511, USA}

\author{Jinglei Cheng}
\affiliation{%
 Department of Computer Science, University of Pittsburgh, Pittsburgh, PA 15261, USA
}%

\author{Guangyi Li}
\affiliation{%
 Department of Computer Science, University of Pittsburgh, Pittsburgh, PA 15261, USA
}%
\affiliation{%
 Department of Electrical Engineering and Computer Science, University of Michigan, Ann Arbor, MI 48109, USA
}%

\author{Zeguan Wu}
\affiliation{%
 Department of Computer Science, University of Pittsburgh, Pittsburgh, PA 15261, USA
}%

\author{Zolt\'{a}n Zimbor\'{a}s}
\email{zoltan.zimboras@helsinki.fi}
\affiliation{%
 University of Helsinki, Yliopistonkatu 4, 00100 Helsinki, Finland
}%

\author{Victor S. Batista}
\email{victor.batista@yale.edu}
\affiliation{Department of Chemistry, Yale University, New Haven, CT 06511, USA}
\affiliation{Yale Quantum Institute, Yale University, New Haven, CT 06511, USA}

\author{Junyu Liu}
\email{junyuliu@pitt.edu}
\affiliation{%
 Department of Computer Science, University of Pittsburgh, Pittsburgh, PA 15261, USA
}%

\date{\today}

\begin{abstract}
Moving variational quantum algorithms from noisy intermediate-scale quantum (NISQ) hardware to early fault-tolerant devices changes both how a circuit executes and how its parameters are optimized. We separate these two effects for the variational quantum eigensolver (VQE) on H$_2$ in a minimal basis, an exact two-qubit problem, protected by the $[[5,1,3]]$ code using paired training and frozen-parameter evaluation. Under ideal syndrome extraction and single-fault recovery, protected Clifford errors in the energy and exact gradient fall from first to second order in the physical Clifford noise strength $\lamc$, while pre-encoding noise on injected rotation states stays first order. In an exact logical-level simulation of the 19-qubit encoded protocol, encoding lowers the final energy error up to $\lamc=0.15$, cutting it by $195$~mHa at $\lamc=0.05$ ($176$~mHa from execution bias and $19$~mHa from a better learned state that proves sensitive to optimizer tuning), before reversing near the decoder fixed point $\lamc\simeq0.19$. At a fixed qubit-shot budget, a second concatenation level helps only above a break-even shot count, located within a factor of two to four by a two-parameter semi-empirical rule. With hardware-rate molecular noise, full protection under ideal recovery leaves a second-order bias ($0.24$~mHa at $20\times$ nominal rates) roughly four times below the 800-sample standard error of probabilistic error cancellation (PEC) despite a squared one-norm overhead of $1.002$, showing that estimator variance, not one-norm overhead, decides whether mitigation after correction is worthwhile. Conversely, pre-encoding rotation noise or first-order recovery faults restore a first-order residual where PEC pays off at $10^3$--$10^4$ accepted samples.
\end{abstract}
\maketitle

\section{Introduction}
Variational quantum algorithms (VQAs)~\cite{Cerezo_2021}, and in particular the variational quantum eigensolver (VQE)~\cite{Peruzzo_2014}, remain leading candidates for near-term quantum demonstrations on noisy intermediate-scale quantum (NISQ) processors~\cite{Preskill_2018,Bharti_2022}, with molecular ground-state calculations already realized on trapped-ion and superconducting devices~\cite{Hempel_2018,Kandala_2017}. However, because VQAs operate through an iterative hybrid quantum--classical feedback loop, physical noise affects not only a final expectation value, but also finite-shot energy estimates, parameter gradients, update trajectories, and the variational state ultimately selected within a finite measurement budget. Understanding the transition from NISQ devices toward early fault-tolerant quantum computers therefore requires evaluating quantum error correction (QEC)~\cite{Gottesman_1997,Nielsen_2010}, compilation, and quantum error mitigation (QEM)~\cite{Temme_2017,Endo_2018,Cai_2023} as coupled components of the entire variational loop rather than at the level of isolated gates.

Early fault-tolerant proposals occupy the intermediate regime between unencoded NISQ hardware and large-scale fault-tolerant quantum computing~\cite{katabarwa_2024,liang_2024}. Although stabilizer codes suppress logical Clifford error rates below a scheme-dependent physical threshold~\cite{Gottesman_1997,Nielsen_2010}, universal variational circuits also rely on continuous non-Clifford rotations. Implementing those rotations via Clifford+$T$ synthesis with magic-state distillation~\cite{dawson2005solovaykitaevalgorithm,Bravyi_Kitaev_2005} or via analog state injection~\cite{Akahoshi_2024} introduces very different gate counts, residual noise profiles, acceptance probabilities, and sampling overheads. Recent studies reduce these non-Clifford costs through partially protected architectures~\cite{Akahoshi_2024,Toshio_2025}, mitigated magic dilution~\cite{Luthra_2025}, error-structure-tailored rotations~\cite{zeng_2025}, partial QEC tailored to VQAs~\cite{dangwal_2025}, adaptive in-situ encoding~\cite{yin_2025}, and combined circuit division and error mitigation~\cite{dutkiewicz_2025}. Complementing these architecture-level proposals, compilation-level break-even analyses~\cite{hao_2025} and synthesis-oriented studies of fault-tolerant VQE~\cite{Sayginel_2024} quantify logical resource requirements and circuit accuracy. Encouraging as these advances are, prior work primarily evaluates resource overheads, compiled circuit fidelity, or isolated final energies. What remains unclear is how noise propagates \emph{through the optimization loop} itself, separating execution bias from learned-state quality, and how the residual logical bias surviving each level of protection compares with the sampling variance of the mitigation estimator used to cancel it.

\begin{figure*}[t]
\centering
\includegraphics[width=\textwidth]{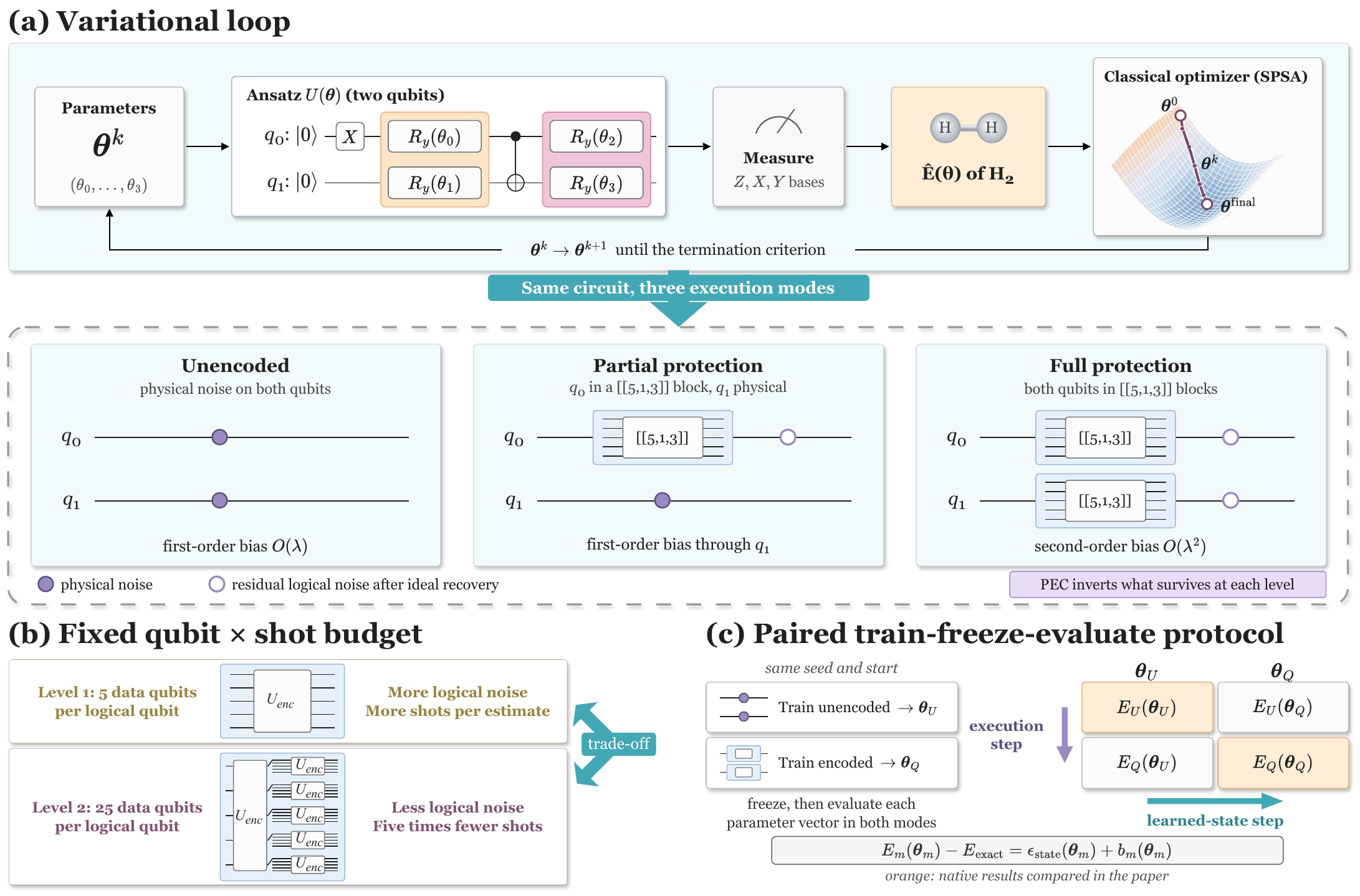}
\caption{Overview of the study. (a) Variational loop: the two-qubit ansatz $U(\tht)$, shot-based estimation of the H$_2$ energy in the $Z$, $X$, $Y$ bases, and the SPSA parameter update. The same circuit is executed unencoded, with $q_0$ in a $[[5,1,3]]$ block (partial protection), or with both qubits protected (full protection); open circles mark the logical noise that survives ideal recovery, and PEC inverts the noise surviving at each level. (b) Fixed qubit$\times$shot budget: a second concatenation level lowers the logical noise but leaves five times fewer shots per energy estimate. (c) Paired train-freeze-evaluate protocol: the unencoded- and encoded-trained parameters $\tht_U,\tht_Q$ are frozen and evaluated under both execution modes, separating the execution step (bias $b_m$) from the learned-state step ($D_{\rm ideal}$).}
\label{fig:workflow}
\end{figure*}

In this paper, we investigate these coupled mechanisms in a controlled, exactly solvable molecular test bed (Section~\ref{sec:protocol}): H$_2$ in the minimal STO-3G basis, which reduces exactly to a two-qubit ground-state problem, encoded in the five-qubit $[[5,1,3]]$ code~\cite{laflamme_1996} with continuous rotations compiled via postselected rotation-state injection (Figure~\ref{fig:workflow}). Protecting both molecular qubits alongside a reusable resource block and four syndrome ancillas defines a 19-qubit encoded protocol whose conditional output distribution admits an exact logical-level reduction. To isolate the underlying optimization and mitigation mechanisms cleanly before incorporating hardware-specific gadget overheads, our baseline analysis treats encoding, syndrome extraction, decoding, and (in the optimization-loop sweep) the logical entangling gate as ideal. Importantly, instead of leaving those idealizations unexamined, we also quantify how the baseline conclusions shift under pre-encoding rotation noise, first-order faulty recovery rounds, and mismatched mitigation models, and we summarize the exact role and limits of each assumption in Section~\ref{sec:limits}.

Specifically, we combine an analytic low-noise mechanism with three complementary numerical studies. First, we show analytically that ideal single-fault recovery suppresses protected Clifford contributions to the energy, exact gradient, and gradient-descent parameter updates from first to second order in the physical Clifford noise strength, while pre-encoding noise on injected rotation states remains first order (Section~\ref{sec:theory}). Second, we introduce a paired train--freeze--cross-evaluate protocol that cleanly splits the final energy error into \emph{execution bias} and \emph{learned-state error}, and we apply it to the 19-qubit encoded protocol to locate where encoding improves accuracy, where its advantage reverses, and which error component remains robust under optimizer tuning (Section~\ref{sec:explicit}). Third, we compare one, two, and three concatenation levels at a fixed qubit-shot budget, together with a repeat-until-success time-budget accounting, deriving and testing a semi-empirical break-even rule for optimal code depth (Section~\ref{sec:concat}). Fourth, we construct exact population-moment recursions for rare-branch trajectory and probabilistic error cancellation (PEC) estimators along an unencoded-to-partial-to-full protection ladder, demonstrating that estimator variance, rather than the squared one-norm sampling overhead, determines when post-correction mitigation pays off, and quantifying how pre-encoding noise, noisy recovery, and channel mismatch alter that threshold (Section~\ref{sec:pec}). Finally, Section~\ref{sec:limits} synthesizes the resulting design principles, limitations, and outlook.

\section{Models and evaluation protocol}
\label{sec:protocol}

\subsection{Hamiltonian and ansatz}
We study molecular hydrogen (H$_2$) in the minimal STO-3G basis. Here, the two spatial orbitals $\sigma_g$ and $\sigma_u$ form the $(2e,2o)$ active space, which coincides with the full configuration space of the basis. Because the singlet single excitation carries $u$ symmetry and does not couple to either the $g$-symmetric Hartree--Fock determinant $\ket{10}$ or the double excitation $\ket{01}$, the ground-state problem lives strictly inside the odd-parity sector spanned by $\{\ket{01},\ket{10}\}$. Expressing this block in Pauli form (with the even-parity sector set degenerate at the singly excited diagonal energy) yields the two-qubit Hamiltonian
\begin{align}
H(R)={}&g_0 I+g_1 ZI+g_2 IZ+g_3 ZZ\nonumber\\
&+g_4(XX+YY) ~,\qquad g_2=-g_1 ~,
\label{eq:hamiltonian}
\end{align}
whose bond-length-dependent coefficients are listed in Table~\ref{tab:coef}. This two-qubit representation is exact within STO-3G: at every geometry in Table~\ref{tab:coef}, its ground-state energy $E_{\mathrm{exact}}$ reproduces both full-space FCI and CASCI to machine precision (both $\lvert\mathrm{CASCI}-\mathrm{model}\rvert$ and $\lvert\mathrm{FCI}-\mathrm{model}\rvert$ lie below $10^{-6}$~mHa). All molecular integrals are generated with PySCF using qubit ordering $q_0\otimes q_1$ with $\ket{10}$ denoting the Hartree--Fock determinant. Note that the correlation energy $E_c=E_{\mathrm{exact}}-E_{\mathrm{RHF}}$ grows from $-20.5$~mHa at equilibrium ($R=0.74$~\AA) to $-233.1$~mHa at $R=2.5$~\AA; thus, Hartree--Fock already misses chemical accuracy ($1.6$~mHa) by a factor of $13$ at equilibrium, and stretched geometries probe strongly correlated regimes.

\begin{figure*}[t]
\centering
\includegraphics[width=\textwidth]{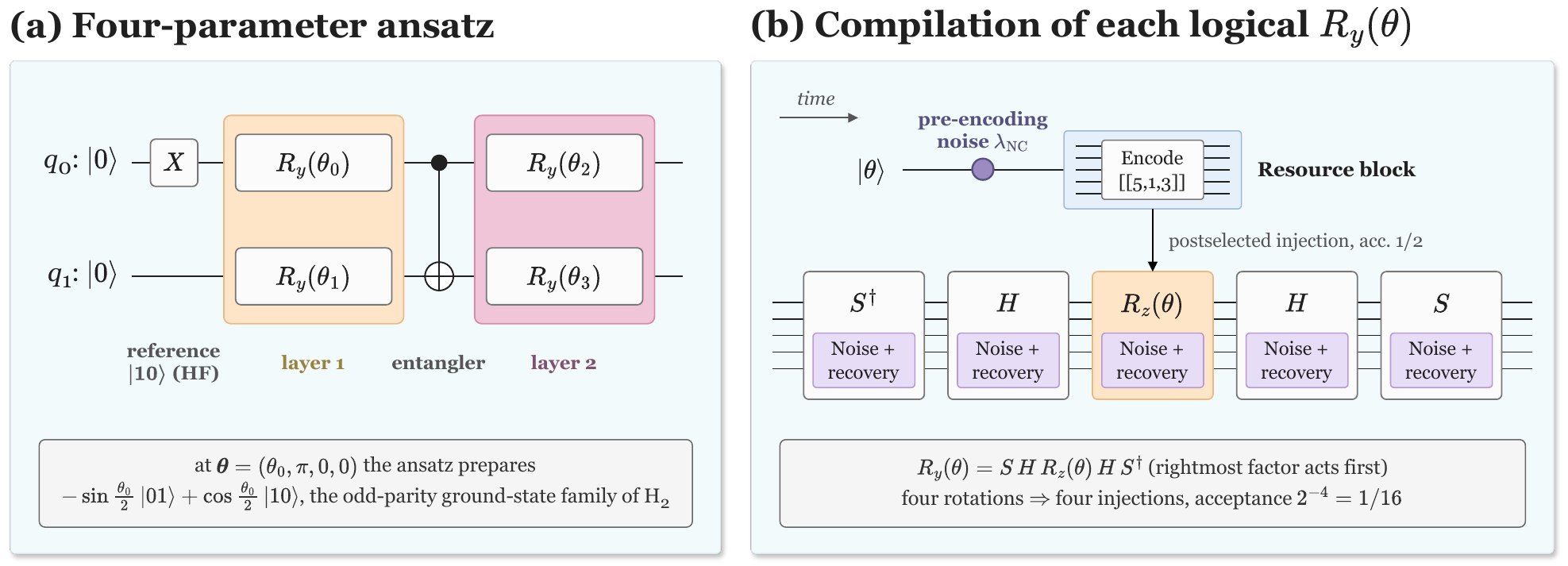}
\caption{Ansatz and compilation. (a) The four-parameter hardware-efficient ansatz of Eq.~\eqref{eq:U}: an $X$ gate prepares the Hartree--Fock state $\ket{10}$, followed by two layers of $R_y$ rotations separated by a CNOT. (b) Each logical $R_y(\theta)=SHR_z(\theta)HS^\dagger$ is compiled into Clifford gates, each followed by noise and ideal recovery, and an $R_z$ rotation implemented by postselected rotation-state injection (acceptance $1/2$ per injection, $1/16$ for the four rotations); pre-encoding noise $\lamnc$ acts on the injected resource state.}
\label{fig:ansatz}
\end{figure*}

To prepare trial states for Eq.~\eqref{eq:hamiltonian}, we use the four-parameter hardware-efficient ansatz
\begin{align}
U(\tht)=[R_y(\theta_2)\otimes R_y(\theta_3)]\,\mathrm{CX}_{01}\,[R_y(\theta_0)\otimes R_y(\theta_1)]X_0 ~,
\label{eq:U}
\end{align}
which spans every real odd-parity state and attains the exact ground state at all eight bond lengths (verified numerically to $10^{-6}$~Ha across all $R$ and to $10^{-12}$~mHa at $R=0.74$~\AA). In fact, setting $\theta_1=\pi$ and $\theta_2=\theta_3=0$ yields
\begin{align}
U(\theta_0,\pi,0,0)\ket{00}=-\sin\frac{\theta_0}{2}\ket{01}+\cos\frac{\theta_0}{2}\ket{10} ~,
\label{eq:ansatz_odd_reachability}
\end{align}
which directly parameterizes the exact ground-state manifold. Because the exact optimum lies on this reachable manifold, Eq.~\eqref{eq:U} serves as a controlled test bed for isolating noise and optimization effects rather than ansatz expressibility. Both the bare circuit and its encoded compilation are illustrated in Figure~\ref{fig:ansatz}.

\begin{table}[t]
\caption{Hamiltonian coefficients of Eq.~\eqref{eq:hamiltonian} (Hartree), exact ground-state energy $E_{\rm exact}$, and correlation energy $E_c=E_{\rm exact}-E_{\rm RHF}$ (mHa).}
\label{tab:coef}
\footnotesize\setlength{\tabcolsep}{3.5pt}
\begin{ruledtabular}
\begin{tabular}{cccccrr}
$R$ (\AA) & $g_0$ & $g_1$ & $g_3$ & $g_4$ & $E_{\rm exact}$ & $E_c$\\
\hline
0.50&$\phantom{-}0.1106$&0.5831&$-0.0125$&0.0844&$-1.0552$&$-12.2$\\
0.60&$-0.1252$&0.4940&$-0.0121$&0.0869&$-1.1163$&$-15.2$\\
0.74&$-0.3383$&0.3948&$-0.0112$&0.0906&$-1.1373$&$-20.5$\\
0.90&$-0.4823$&0.3098&$-0.0100$&0.0953&$-1.1206$&$-28.6$\\
1.20&$-0.6117$&0.2002&$-0.0070$&0.1049&$-1.0567$&$-51.6$\\
1.50&$-0.6569$&0.1291&$-0.0042$&0.1148&$-0.9981$&$-87.3$\\
2.00&$-0.6640$&0.0606&$-0.0014$&0.1296&$-0.9486$&$-164.8$\\
2.50&$-0.6491$&0.0271&$-0.0004$&0.1411&$-0.9361$&$-233.1$
\end{tabular}
\end{ruledtabular}
\end{table}

\subsection{Noise conventions}
\label{sec:noise}

Throughout this paper, we model $n$-qubit depolarizing noise by the standard channel~\cite{Aer_depolarizing}
\begin{align}
\mathcal{D}_\lambda(\rho)=(1-\lambda)\rho+\lambda\Tr(\rho)\frac{I}{d} ~,\qquad d=2^n ~,
\end{align}
which is equivalent to applying a uniformly drawn nonidentity Pauli error with total probability
\begin{align}
p=(1-4^{-n})\lambda ~,
\label{eq:noise_conversion}
\end{align}
where $n$ counts the physical qubits acted on by the channel (so that $p=3\lambda/4$ for $n=1$ and $p=15\lambda/16$ for $n=2$). We reserve $\lambda$ for depolarizing strengths and $p$ for total nonidentity Pauli error probabilities, converting explicitly whenever ambiguity could arise. Here, $\lamc$ denotes the physical depolarizing strength per data qubit after each protected Clifford operation, whereas $\lamnc$ denotes the depolarizing strength acting on each unencoded $R_z$ resource state prior to encoding.

\subsection{Two simulation frameworks}
\label{sec:frameworks}

Because optimizing a variational circuit under strong physical noise and canceling small residual logical biases at hardware error rates probe distinct physical regimes, our numerical study employs two complementary simulation frameworks, summarized side by side in Table~\ref{tab:frameworks}. Both frameworks share the H$_2$ Hamiltonian of Eq.~\eqref{eq:hamiltonian} and the ansatz of Eq.~\eqref{eq:U}. The first framework (Sections~\ref{sec:explicit} and~\ref{sec:concat}) sweeps a broad range of physical Clifford noise strengths $\lamc\in[0.005,0.25]$ with fixed pre-encoding resource-state noise $\lamnc=0.002$ and simultaneous perturbation stochastic approximation (SPSA) training~\cite{Spall_1992}, enabling us to trace how logical encoding reshapes the optimization trajectory, locate the high-noise crossover, and quantify fixed-budget concatenation trade-offs. On the other hand, the second framework (Section~\ref{sec:pec}) calibrates physical gate error rates to Quantinuum H2-1 hardware metrics ($p_1=7.05\times10^{-5}$, $p_2=1.5\times10^{-3}$) scaled by $r\in[1,200]$, includes a gate-level two-qubit fault on the logical CX, and pairs COBYLA optimization~\cite{Powell_1994} with gate-wise PEC to test how the residual bias surviving each level of protection competes with mitigation variance. Note that the two frameworks differ in where rotation noise enters (before encoding versus inside the code block, as summarized in Table~\ref{tab:frameworks}); we bridge this difference explicitly in Section~\ref{sec:pec} and discuss its implications in Section~\ref{sec:limits}.

\begin{table*}[t]
\caption{Comparison of the two simulation frameworks used in this paper. Both share Eqs.~\eqref{eq:hamiltonian} and~\eqref{eq:U}, but probe complementary noise regimes and differ in where rotation noise enters, which sets the leading order of the full-protection residual bias.}
\label{tab:frameworks}
\footnotesize
\renewcommand{\arraystretch}{1.25}
\begin{ruledtabular}
\begin{tabular}{lll}
Feature & \textbf{19-qubit protocol, logical reduction} (Sections~\ref{sec:explicit}--\ref{sec:concat}) & \textbf{Effective molecular model} (Section~\ref{sec:pec})\\[3pt]
\hline
\rule{0pt}{2.8ex}Rotation noise & \parbox[t]{7.2cm}{\raggedright $\lamnc=0.002$ on the resource state \emph{before} encoding: $O(\lamnc)$} & \parbox[t]{7.2cm}{\raggedright $p_{\rm rot}=p_1$ \emph{inside} the block: corrected at single-fault order}\\[4pt]
Clifford noise & \parbox[t]{7.2cm}{\raggedright $\lamc\in[0.005,0.25]$ per data qubit} & \parbox[t]{7.2cm}{\raggedright $p_1=7.05\times10^{-5}$ per substep, scaled by $r\in[1,200]$}\\[4pt]
Two-qubit gate & \parbox[t]{7.2cm}{\raggedright Ideal pieceable logical CX} & \parbox[t]{7.2cm}{\raggedright Gate-level fault, weight $\le1$ per block, probability $p_2=1.5\times10^{-3}r$}\\[4pt]
Optimizer & \parbox[t]{7.2cm}{\raggedright SPSA, 20 paired seeds, plateau stop (plus fixed-budget controls)} & \parbox[t]{7.2cm}{\raggedright COBYLA, $\le300$ evaluations}\\[4pt]
Mitigation & \parbox[t]{7.2cm}{\raggedright None} & \parbox[t]{7.2cm}{\raggedright PEC with gate-wise sampled inverses}\\[4pt]
Question & \parbox[t]{7.2cm}{\raggedright Does encoding improve the trained result, and through which channel?} & \parbox[t]{7.2cm}{\raggedright What survives each protection level, and is canceling it worth the samples?}\\[2pt]
\end{tabular}
\end{ruledtabular}
\end{table*}

\subsection{Encoded execution and evaluation}
\label{sec:encoded}

In the encoded protocol, each molecular qubit occupies a $[[5,1,3]]$ block; together with one reusable resource block and four syndrome ancillas, this forms a 19-qubit register. Each logical $R_y$ gate compiles as $R_y(\theta)=SHR_z(\theta)HS^\dagger$ with postselected $R_z$ injection (total acceptance $2^{-4}=1/16$ across the four rotations), while the logical CX uses the pieceable construction of Ref.~\cite{Yoder_2016} with bare-ancilla syndrome extraction~\cite{RyanAnderson_2022}. Under the stated noise assumptions, this 19-qubit circuit reduces exactly to a $4\times4$ logical density matrix (Appendix~\ref{app:concatenation}), collapsing the four Clifford gates around each injection into one logical depolarizing channel and mapping pre-encoding noise to an uncorrected logical $Y$ error. Sections~\ref{sec:explicit} and~\ref{sec:concat} evaluate the protocol through this exact reduction, which we independently verify against a gate-level 19-qubit simulation in Appendix~\ref{app:concatenation}.

To separate final execution bias from optimization quality, we train unencoded ($m=U$) and encoded ($m=Q$) circuits with SPSA using 20 paired seeds, freeze $\tht_U$ and $\tht_Q$, and re-evaluate both under native and cross modes with fresh shots. Our primary endpoint is the paired absolute-error contrast
\begin{align}
\Delta_{\mathrm{abs}}=\lvert E_Q(\tht_Q)-E_{\mathrm{exact}}\rvert-\lvert E_U(\tht_U)-E_{\mathrm{exact}}\rvert ~,
\label{eq:delta_abs}
\end{align}
where negative values favor encoding, accompanied by hierarchical bootstrap and seed-level Student-$t$ intervals (Appendix~\ref{app:state_quality}). All reported numbers are generated with the reproducible notebook (Data and code availability), which includes built-in analytic self-checks.

\section{Single-fault correction and the optimization loop}
\label{sec:theory}

We now connect single-fault error correction in the $[[5,1,3]]$ code directly to the mean energy, its exact parameter gradient, and multi-step parameter updates. In doing so, we establish why ideal recovery suppresses protected Clifford errors to second order while leaving pre-encoding injection noise at first order, and why local depolarizing noise not only shifts the energy upward, but also deforms the variational landscape.

\textbf{Leading-order bias suppression.} Because the distance-3 $[[5,1,3]]$ decoder corrects every single-qubit physical Pauli fault on a five-qubit block, ideal recovery after each protected Clifford gate maps independent physical depolarizing noise of strength $\lamc$ to an isotropic logical depolarizing channel whose strength begins at second order,
\begin{align}
\lambda_L(\lamc)=\frac{15}{2}\lamc^2+O(\lamc^3) ~,
\label{eq:leading_logical_noise}
\end{align}
where the complete degree-5 polynomial $\lambda_L(\lamc)$ [Eq.~\eqref{eq:logical_poly}] and its weight enumerators are derived in Appendix~\ref{app:decoder} and verified by brute-force enumeration over all $4^5=1024$ five-qubit Pauli strings. Writing the mean energy under execution mode $m\in\{U,Q\}$ as $E_m(\tht)=g_0+\sum_P h_P\langle P\rangle_m(\tht)$, where encoded expectations are conditioned on accepted postselections, expanding at low physical noise for a fixed compiled circuit gives
\begin{align}
E_U(\tht)&=E_{\mathrm{ideal}}(\tht)+\lamc f_U(\tht)+\lamnc r_U(\tht)+\cdots ~,\nonumber\\
E_Q(\tht)&=E_{\mathrm{ideal}}(\tht)+\lamc^2 f_Q(\tht)+\lamnc r_Q(\tht)+\cdots ~,
\label{eq:leading_energy_noise}
\end{align}
where the smooth functions $f_U,f_Q$ collect the leading Clifford contributions, $r_U,r_Q$ collect the leading pre-encoding non-Clifford contributions, and the encoded expansion incorporates normalization by the postselection acceptance probability (Appendix~\ref{app:optimization_effects}).

Differentiating Eq.~\eqref{eq:leading_energy_noise} at fixed noise strengths on a compact parameter domain where acceptance remains bounded away from zero preserves the leading noise orders. Thus, the exact gradient bias $\bm{b}_m(\tht)=\nabla E_m(\tht)-\nabla E_{\mathrm{ideal}}(\tht)$ obeys
\begin{align}
\bm{b}_U(\tht)&=O(\lamc)+O(\lamnc) ~,\nonumber\\
\bm{b}_Q(\tht)&=O(\lamc^2)+O(\lamnc) ~.
\label{eq:gradient_bias_orders}
\end{align}
For a single gradient-descent step with learning rate $\eta>0$ from a common parameter vector $\tht$, one can see that the noisy update $\tht_m^+=\tht-\eta\nabla E_m(\tht)$ deviates from the ideal update by $-\eta\bm{b}_m(\tht)$, suppressing the protected Clifford deviation from $O(\eta\lamc)$ to $O(\eta\lamc^2)$ while leaving the resource-state floor at $O(\eta\lamnc)$. Moreover, the finite-time trajectory bound of Appendix~\ref{app:optimization_effects} shows that this noise-order suppression persists over any fixed number of gradient-descent steps starting from a shared initialization.

\textbf{Landscape shift and scaling check.} To see intuitively why noise perturbs the learned variational parameters rather than merely adding a constant offset to the energy, consider the analytic output-channel model in Appendix~\ref{app:output_channels}, where independent depolarizing channels $\mathcal{D}_\lambda\otimes\mathcal{D}_\lambda$ act at the output of the ideal ansatz with Pauli attenuation factor $s=1-\lambda$. Under this channel, one-body terms ($ZI,IZ$) in Eq.~\eqref{eq:hamiltonian} attenuate linearly in $s$, whereas two-body terms ($ZZ,XX+YY$) attenuate quadratically as $s^2$. This unequal attenuation alters the relative weight of one- and two-body operators, rotating the exact gradient and shifting the optimal odd-parity state angle even though Eq.~\eqref{eq:U} reaches the exact ground state. Replacing $\lambda$ by $\lambda_L(\lambda)$ under ideal single-fault recovery suppresses both the gradient bias and the optimal-state shift from $O(\lambda)$ to $O(\lambda^2)$ throughout $0<\lambda<\lambda_{\mathrm{th}}$, where $\lambda_{\mathrm{th}}=1-\sqrt{6}/3\simeq0.1835$ is the single-operation decoder fixed point [Eq.~\eqref{eq:threshold}].

\begin{figure*}[t]
\centering
\includegraphics[width=0.88\textwidth]{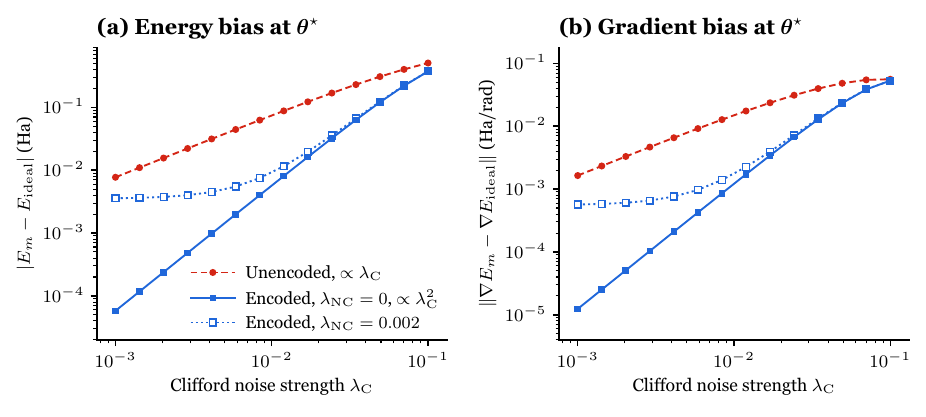}
\caption{Exact (infinite-shot) biases at the ideal optimum versus the Clifford noise strength $\lamc$ at $R=0.74$~\AA. (a) Energy bias $|E_m(\tht^\star)-E_{\rm ideal}(\tht^\star)|$; (b) gradient bias $\|\nabla E_m-\nabla E_{\rm ideal}\|$. Unencoded execution (dashed), encoded execution with $\lamnc=0$ (solid) and with $\lamnc=0.002$ (dotted). The unencoded biases scale linearly and the encoded ones quadratically in $\lamc$ until the $\lamnc$ floor.}
\label{fig:bias}
\end{figure*}

Evaluating the exact (infinite-shot) energy and gradient biases of the compiled H$_2$ circuit at the ideal optimum $\tht^\star$ confirms these scaling laws numerically (Figure~\ref{fig:bias}). On a log--log scale, the unencoded energy and gradient biases exhibit slope $\approx1$, whereas the encoded biases exhibit slope $\approx2$ for $\lamc\lesssim0.02$ at $\lamnc=0$, flattening onto the first-order non-Clifford floor when $\lamnc=0.002$. For a single protected Clifford operation, Eq.~\eqref{eq:logical_poly} yields suppression ratios $\lambda_L/\lamc=0.037$, $0.345$, and $0.868$ at $\lamc=0.005$, $0.05$, and $0.15$, respectively, so the numerical sweeps in Section~\ref{sec:explicit} span from strong quadratic suppression through the approach to the fixed point $\lambda_{\mathrm{th}}\simeq0.1835$.

We emphasize that Eqs.~\eqref{eq:leading_energy_noise}--\eqref{eq:gradient_bias_orders} apply strictly to exact gradients under ideal single-fault recovery. In practice, the training sweeps of Section~\ref{sec:explicit} employ finite-shot, clipped SPSA updates whose stochastic variance can mask small gradient-bias improvements, and faulty syndrome extraction introduces first-order logical errors that lower the effective crossover, an effect we quantify directly in Section~\ref{sec:pec}.

\section{Encoded-protocol simulation: execution bias versus learned state}
\label{sec:explicit}

To separate the accuracy of circuit execution from the quality of the optimized parameters, we define at fixed $\tht$ the non-negative learned-state error $\epsilon_{\mathrm{state}}(\tht)=E_{\mathrm{ideal}}(\tht)-E_{\mathrm{exact}}\ge0$ and the execution bias $b_m(\tht)=E_m(\tht)-E_{\mathrm{ideal}}(\tht)$, so that the total signed energy error is given by
\begin{align}
E_m(\tht_m)-E_{\mathrm{exact}}=\epsilon_{\mathrm{state}}(\tht_m)+b_m(\tht_m) ~.
\label{eq:state_execution_error}
\end{align}
Here, we apply this decomposition across a Clifford-noise sweep of the 19-qubit encoded protocol at $R=0.74$~\AA\ and fixed pre-encoding noise $\lamnc=0.002$, using 20 paired training seeds at each of seven strengths $\lamc\in[0.005,0.25]$.

\begin{figure*}[t]
\centering
\includegraphics[width=\textwidth]{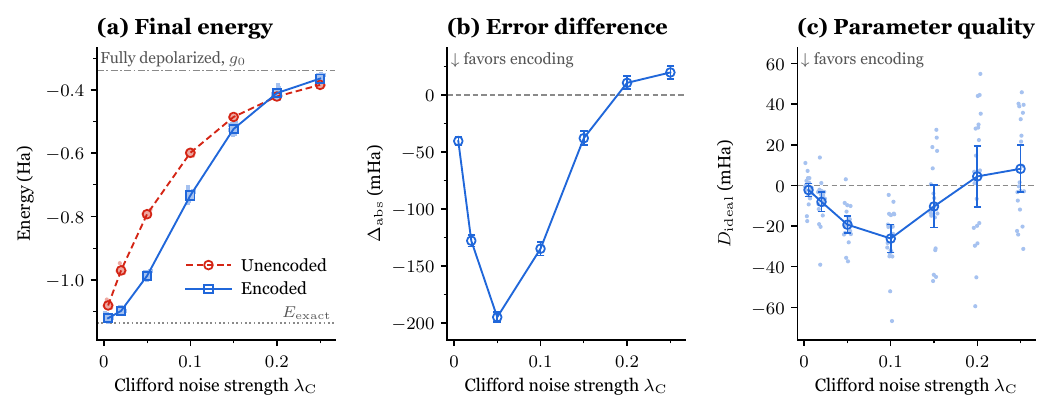}
\caption{Energy accuracy and learned-parameter quality for H$_2$ at $R=0.74$~\AA\ and $\lamnc=0.002$, with 20 paired training seeds at each $\lamc$. (a) Native energies $E_U(\tht_U)$ and $E_Q(\tht_Q)$ (circles/dashed: unencoded; squares/solid: encoded; dotted: $E_{\rm exact}$; dash-dotted: fully depolarized energy $g_0$). (b) Paired absolute-error difference $\Delta_{\rm abs}$ with hierarchical bootstrap 95\% intervals. (c) Ideal-energy difference $D_{\rm ideal}$ with seed-level Student-$t$ 95\% intervals. Negative values in (b,c) favor encoding.}
\label{fig:energy}
\end{figure*}

\textbf{Energy accuracy and learned-state quality.} Across the low-to-intermediate noise regime up to $\lamc=0.15$, logical encoding consistently lowers the final energy error: at every strength in this range, the hierarchical 95\% confidence interval of $\Delta_{\mathrm{abs}}$ excludes zero in favor of encoding, with all 20 pairs improving (Figure~\ref{fig:energy}). For instance, at $\lamc=0.05$, the mean absolute errors are $344.6$~mHa (unencoded) and $149.6$~mHa (encoded), yielding $\Delta_{\mathrm{abs}}=-195.0$~mHa (hierarchical interval $[-199.3,-190.8]$~mHa). Decomposing this gain via Eq.~\eqref{eq:state_execution_error} shows that execution bias accounts for roughly $90\%$ of the improvement, dropping from $306.2$ to $129.7$~mHa (a reduction of $176.5$~mHa), while the ideal energy of the trained state improves by $19.3$~mHa ($[-23.6,-15.0]$~mHa). At the lowest tested noise strength, $\lamc=0.005$, encoding lowers the mean absolute error from $56.2$ to $15.8$~mHa primarily through execution bias ($43.1\to5.3$~mHa), whereas the learned-state difference $D_{\mathrm{ideal}}=E_{\mathrm{ideal}}(\tht_Q)-E_{\mathrm{ideal}}(\tht_U)=-2.2$~mHa ($[-5.4,+0.9]$~mHa) remains statistically unresolved.

Extending this comparison across the full sweep [Figure~\ref{fig:energy}(c)], one can see that $D_{\mathrm{ideal}}$ stays significantly negative (seed-level 95\% interval excluding zero) throughout the intermediate noise window, not only at $\lamc=0.05$, but also at $\lamc=0.02$ ($-8.1$~mHa) and $\lamc=0.10$ ($-26.1$~mHa, $[-33.0,-19.2]$), before becoming borderline at $\lamc=0.15$ ($-10.3$~mHa, $[-20.7,0.0]$) and consistent with zero for $\lamc\ge0.20$.

\textbf{Optimizer-protocol controls.} Because the plateau stopping rule terminates nearly all trajectories at or near its 30-update minimum (all 280 runs stop within 50 updates and 192 stop at the minimum, with means of $30.0$--$30.9$ unencoded updates versus $31.4$--$34.2$ encoded updates), the learned-state difference $D_{\mathrm{ideal}}$ could in principle reflect the stopping rule rather than encoding itself. To test this possibility, we repeated the comparison with 20 fresh paired seeds under two controlled protocols: (i) a fixed budget of 60 updates for both modes, and (ii) a fixed budget with the SPSA step scale tuned separately per mode on independent seeds and random initial parameters. Under protocol~(i), the learned-state advantage persists, giving $D_{\mathrm{ideal}}=-13.4$~mHa ($[-15.7,-11.0]$) at $\lamc=0.05$ and $-22.2$~mHa ($[-27.8,-16.6]$) at $\lamc=0.10$. Under protocol~(ii), scanning the step scale over a factor of 60 ($0.1$--$6.0$) selects $1.5$ for both modes at both strengths (confirming that the optimum is bracketed) and preserves the sign of the difference: $D_{\mathrm{ideal}}=-16.4$~mHa ($[-33.6,+0.9]$; median $-4.1$~mHa, Wilcoxon $p=0.01$) at $\lamc=0.05$ and $-86.1$~mHa ($[-166.4,-5.8]$; median $-11.9$~mHa, $p=0.02$) at $\lamc=0.10$, with the means dominated by heavy tails from random initializations.

However, further testing shows that this step-scale outcome is not robust. Because the step scale is chosen from a small number of noisy runs, repeating the selection across eight independent seed sets shifts the unencoded value between $1.5$ and $2.5$ (and up to $4.0$ at $\lamc=0.10$). The advantage remains significant (Wilcoxon $p<0.05$) in five of eight sets at $\lamc=0.05$ and only one of eight at $\lamc=0.10$, with medians across the set medians of $-4.1$ and $+3.3$~mHa, respectively; since different sets often pick the same pair of scales, they yield only five ($\lamc=0.05$) and four ($\lamc=0.10$) distinct configurations, of which two and one show a significant gain. Thus, the learned-state improvement is sensitive to per-mode optimizer tuning and cannot be claimed as a robust property of logical encoding, whereas the execution-bias reduction does not depend on the optimizer and remains clearly resolved across every tested protocol.

\textbf{High-noise reversal and postselection cost.} Between $\lamc=0.15$ and $0.20$, the paired contrast $\Delta_{\mathrm{abs}}$ changes sign from $-37.9$ to $+10.7$~mHa, with only 4 of 20 pairs favoring encoding at $\lamc=0.20$ and none at $\lamc=0.25$. Linear interpolation of the means places the reversal near $\lamc\simeq0.19$, and the hierarchical bootstrap interval excludes zero on the unencoded side at both $\lamc=0.20$ ($[5.3,16.5]$~mHa) and $0.25$ ($[14.4,25.2]$~mHa). At these noise strengths, both modes approach the fully depolarized energy error $g_0-E_{\mathrm{exact}}=799$~mHa (with native errors of $717$--$773$~mHa). Note that the observed crossing sits close to the single-operation decoder fixed point $\lambda_{\mathrm{th}}\simeq0.1835$ of Eq.~\eqref{eq:threshold}; we emphasize that this agreement reflects consistency with ideal single-operation recovery, instead of an independent prediction of a hardware fault-tolerance threshold.

Finally, because the four-injection acceptance is $1/16$ (verified directly per trajectory in the gate-level 19-qubit cross-check of Appendix~\ref{app:concatenation}), equal raw circuit allocations yield $16$ times fewer accepted shots per basis when encoded, directly motivating the fixed-budget concatenation analysis in Section~\ref{sec:concat}.

\section{Concatenation depth at fixed budget}
\label{sec:concat}
\label{sec:concatenation}

In early fault-tolerant architectures, increasing code distance or concatenation depth suppresses logical noise further, but consumes additional physical qubits that could otherwise be allocated to parallel sampling. Here, we evaluate this trade-off for nested $[[5,1,3]]$ concatenation under fixed qubit-shot and time budgets.

\textbf{Discovery grid and confirmation.} Under ideal nested recovery, the logical depolarizing strength after $L$ concatenation levels is given by the scalar recursion
\begin{align}
\lambda^{(L)}=\lambda_L\circ\cdots\circ\lambda_L(\lamc) ~,
\label{eq:iterated_logical}
\end{align}
whereas pre-encoding injection noise $\lamnc$ is unaffected by concatenation. Charging each raw shot the encoded data-block width $c_L=3\times5^L$ (two data blocks and one resource block) maps a level-one raw-shot allocation $N$ per basis to $N_2=\lfloor N/5\rfloor$ at level two. Note that this stylized cost proxy omits syndrome ancillas, nested recovery depth, and gate durations; any larger per-level overhead would penalize deeper concatenation further.

\begin{figure}[t]
\centering
\includegraphics[width=\columnwidth]{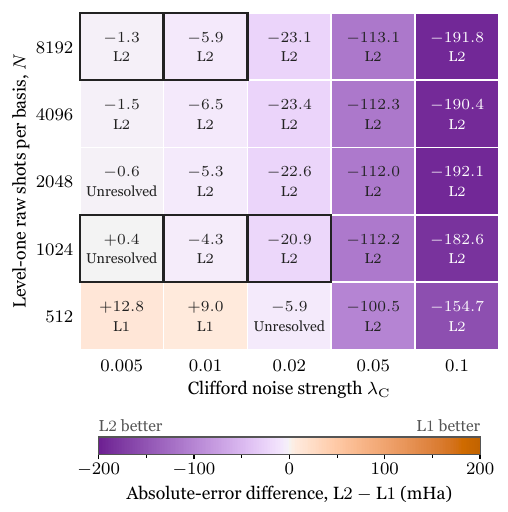}
\caption{Paired mean difference in native absolute energy error (level two minus level one, mHa) over the discovery grid of Clifford strengths $\lamc$ and level-one raw-shot anchors $N$ ($\lamnc=0.002$, 30 training pairs per cell). Positive values favor one level of concatenation, negative values two. Labels L1/L2 mark the preferred level when the pointwise 95\% whole-seed bootstrap interval excludes zero (otherwise ``Unresolved''); outlined cells were re-run with 60 fresh pairs (Table~\ref{tab:conf}).}
\label{fig:conc}
\end{figure}

On a $5\times5$ discovery grid spanning $\lamc\in\{0.005,\dots,0.1\}$ and $N\in\{512,\dots,8192\}$ with 30 paired seeds per cell (Figure~\ref{fig:conc}), level two outperforms level one at every tested budget for $\lamc\ge0.05$ (by $100$--$192$~mHa) and for $N\ge1024$ at $\lamc=0.02$. On the other hand, at the two lowest noise strengths the preferred depth reverses with budget: level one wins at $N=512$ ($+12.8$~mHa at $\lamc=0.005$ and $+9.0$~mHa at $\lamc=0.01$), whereas level two wins at $N=8192$. Re-running five predeclared cells with 60 fresh paired seeds and Bonferroni-adjusted 99\% intervals (Table~\ref{tab:conf}) confirms level-one preference at $(\lamc,N)=(0.005,1024)$ ($+3.10$~mHa, $[+0.95,+5.58]$) and level-two preference at $(0.01,8192)$, $(0.02,1024)$, and, with a smaller effect, $(0.005,8192)$ ($-0.99$~mHa, $[-1.50,-0.41]$), while $(0.01,1024)$ remains unresolved.

\begin{table}[t]
\caption{Fresh-seed confirmation (60 pairs per cell, Bonferroni-adjusted 99\% intervals): paired mean difference of native absolute error (level two minus level one, mHa), split into learned-state and execution-bias terms via Eq.~\eqref{eq:state_execution_error}.}
\label{tab:conf}
\footnotesize\setlength{\tabcolsep}{3.5pt}
\begin{ruledtabular}
\begin{tabular}{ccrcrr}
$\lamc$ & $N$ & $\Delta$ & adjusted 99\% & $\Delta\epsilon_{\rm state}$ & $\Delta b$\\
\hline
0.005 & 1024 & $+3.10$ & $[+0.95,+5.58]$ & $+4.67$ & $-1.57$\\
0.005 & 8192 & $-0.99$ & $[-1.50,-0.41]$ & $+0.53$ & $-1.52$\\
0.01 & 1024 & $-1.44$ & $[-3.46,+0.89]$ & $+4.60$ & $-6.04$\\
0.01 & 8192 & $-5.50$ & $[-6.21,-4.77]$ & $+0.49$ & $-5.99$\\
0.02 & 1024 & $-19.32$ & $[-21.31,-17.12]$ & $+3.60$ & $-22.92$
\end{tabular}
\end{ruledtabular}
\end{table}

\textbf{Break-even rule and level-three test.} Table~\ref{tab:conf} reveals a clean structural separation in the signed decomposition of Eq.~\eqref{eq:state_execution_error}: the execution-bias difference $\Delta b$ depends on $\lamc$ but not on $N$, whereas the learned-state difference $\Delta\epsilon_{\mathrm{state}}$ stays at $+3.6$ to $+4.7$~mHa at $N=1024$ and $\simeq+0.5$~mHa at $N=8192$ across all tested noise strengths. Modeling the execution bias at the ideal optimum as $b(L)\simeq b_{\mathrm{res}}+A\lambda^{(L)}$ and the learned-state error as $\epsilon_{\mathrm{state}}(K)\simeq e_0+C/K$ in terms of the expected accepted shots per basis $K=N_L/16$ yields fitted constants $b_{\mathrm{res}}=3.52$~mHa, $A=7.61$~Ha, $e_0=0.18$~mHa, and $C=107$~mHa (Appendix~\ref{app:level_rule}). Combining both terms gives the level-selection rule and break-even shot budget
\begin{align}
\mathrm{Err}(L)&\simeq e_0+b_{\mathrm{res}}+\frac{16\,C\,5^{L-1}}{N}+A\lambda^{(L)} ~,\label{eq:level_rule}\\
N^\star_L&=\frac{64\cdot5^{L-1}C}{A[\lambda^{(L)}-\lambda^{(L+1)}]} ~.\label{eq:break_even}
\end{align}

Equation~\eqref{eq:break_even} predicts break-even raw-shot anchors $N^\star_1\simeq4900$, $1200$, and $320$ per basis at $\lamc=0.005$, $0.01$, and $0.02$, respectively, and $N^\star_2\simeq2100$ at $\lamc=0.05$. Without refitting, Eq.~\eqref{eq:level_rule} falls inside the confirmation intervals for two of the five level-one/level-two cells and misses the remaining three by $\lesssim2.3$~mHa (Table~\ref{tab:level_rule_check}), while matching the observed sign in four of five cells (the sole exception being the unresolved cell $(0.01,1024)$).

Extrapolating to level three ($N_3=\lfloor N/25\rfloor$) is less quantitatively accurate: paired $L=3$ versus $L=2$ runs confirm no level-three advantage at $\lamc=0.02$ up to $N=8192$ and show a sign change between $N=1024$ (where $K<5$ lies outside the fit range) and $N=2048$ at $\lamc=0.05$ against the predicted $2100$, but Eq.~\eqref{eq:level_rule} misses the observed difference by up to $11$~mHa (for instance, $+0.55$ predicted versus $-10.45$~mHa observed at $N=2048$). Overall, Eq.~\eqref{eq:break_even} locates the observed break-even within roughly a factor of two at $\lamc=0.01$ and $0.05$ (and for $L=2$ versus $L=3$ at $0.05$) and overestimates it by about a factor of four at $\lamc=0.005$, where the net difference stays below $1.5$~mHa on either side of the crossing. Thus, we view Eqs.~\eqref{eq:level_rule}--\eqref{eq:break_even} as a semi-empirical rule for identifying the preferred depth and locating the break-even within a factor of two to four, instead of a quantitative predictor of individual cell differences.

We emphasize three limits of this scaling rule. First, the observed level-one/level-two reversal occurs at $K\approx13$--$64$ accepted shots per basis; at the $10^4$--$10^6$ shots typical of experimental VQE, the rule favors deeper encoding across all tested $\lamc\ge0.01$. Second, the $\epsilon_{\mathrm{state}}(K)$ fit is specific to this SPSA schedule and only approximately $1/K$: its RMS residual is $1.75$~mHa over the ten distinct values of $K$, and a free-exponent fit $e_0+C/K^\alpha$ yields $\alpha=2.65\pm0.42$, indicating that learned-state error decays faster than $1/K$ over the tested range and explaining why Eq.~\eqref{eq:level_rule} overstates the small-budget penalty in Table~\ref{tab:conf}. Third, treating physical qubits and shots as exchangeable is a stylized accounting; in particular, repeat-until-success (RUS) injection~\cite{Akahoshi_2024} converts the $1/16$ postselection loss into circuit time, as quantified next. The robust qualitative conclusion is that optimal concatenation depth is set jointly by physical noise and measurement budget, with Eq.~\eqref{eq:state_execution_error} identifying whether $\Delta b$ or $\Delta\epsilon_{\mathrm{state}}$ dominates.

\textbf{Time budget under RUS injection.} Under RUS injection, failed rotation attempts are corrected sequentially rather than discarded, so every circuit run is accepted and the postselection penalty becomes time overhead. If each injection attempt lasts a fraction $f$ of a bare circuit run, an accepted run takes $\rho=1+4f$ run slots on average (two attempts per rotation), replacing $K_L=N_L/16$ with $K_L=N_L/\rho$ at equal qubit$\times$time budget. Thus, the break-even of Eq.~\eqref{eq:break_even} becomes $N^\star_L=4\rho\,5^{L-1}C/\{A[\lambda^{(L)}-\lambda^{(L+1)}]\}$, smaller by a factor of $16/\rho$. For $f=0.05$--$0.25$ ($\rho=1.2$--$2.0$), $N^\star_1$ drops from $4.9\times10^3$ to $(0.4$--$0.6)\times10^3$ run slots at $\lamc=0.005$ and from $1.2\times10^3$ to $90$--$150$ at $\lamc=0.01$, while for $\lamc\ge0.02$ it falls below the validity range $K\ge5$ so that level two is preferred at any budget. Note that RUS also doubles the pre-encoding noise per rotation, because each rotation consumes two resource states on average without discarding failed attempts ($\lamnc\to2\lamnc/(1+\lamnc)$); this raises $b_{\mathrm{res}}$ uniformly across levels without moving the break-even.

Direct simulations under RUS accounting ($\rho=1.4$, 60 pairs per cell) confirm this downward shift: level two is already preferred at $N=512$ for both $\lamc=0.005$ ($-0.9$~mHa) and $\lamc=0.01$ ($-5.6$~mHa), precisely where postselection favored level one (Figure~\ref{fig:conc}), and no tested cell favors level one. As before, the modified rule predicts the preferred depth while overestimating the break-even and missing individual cell differences by up to $2.8$~mHa (four of six cells fall outside their intervals). We leave unmodeled hardware overheads, such as retry latency, idle memory noise during retries, and slower nested recovery at level two, for future work.

\section{Residual noise along the protection ladder}
\label{sec:pec}
\label{sec:molecular}

We now turn to the effective molecular model of Table~\ref{tab:frameworks}, scaling the Quantinuum H2-1 gate error rates by $r\in[1,200]$ and applying gate-wise PEC~\cite{Temme_2017,Endo_2018,Cai_2023} to invert the residual channel surviving at each protection level. Because finite trajectory ensembles often draw zero logical faults at low residual error rates, we report both the empirical standard error of saved samples and the exact population standard error computed via moment recursion in Appendix~\ref{app:population_moments}.

\textbf{Nominal rates.} Across all eight bond lengths in Table~\ref{tab:coef}, unencoded noisy VQE at nominal rates ($r=1$) sits $+0.54$ to $+2.14$~mHa above $E_{\mathrm{exact}}$ (mean absolute error $1.14$~mHa), exceeding the $1.6$~mHa chemical-accuracy threshold at the two shortest geometries ($2.14$~mHa at $R=0.50$~\AA). Because ideal COBYLA reaches $E_{\mathrm{exact}}$ to within $10^{-4}$~mHa from the same initializations, this shift is pure execution bias.

\begin{figure*}[t]
\centering
\includegraphics[width=0.88\textwidth]{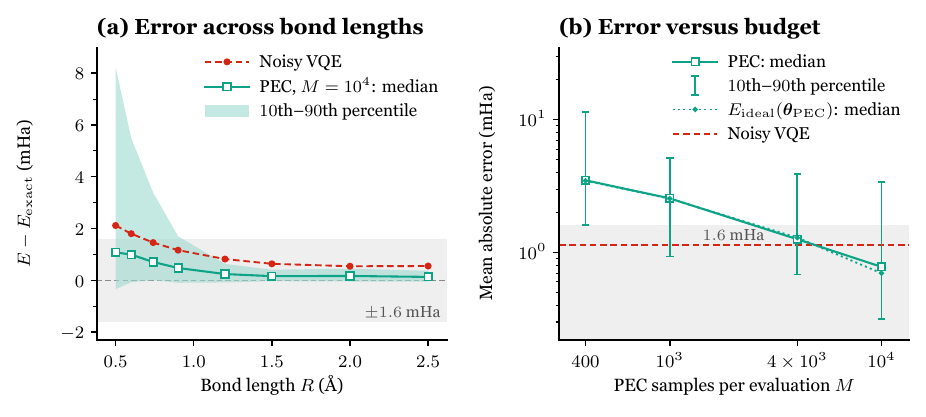}
\caption{Unencoded VQE at nominal error rates across bond lengths. (a) Signed error from $E_{\rm exact}$ for unencoded noisy VQE (circles) and unencoded PEC trained with $M=10^4$ samples per evaluation and freshly evaluated with $10^4$ samples: median (squares) and central 80\% band over 50 random initializations, with the $\pm1.6$~mHa band shaded. (b) Eight-geometry mean absolute error versus $M$: median and 10th--90th percentile of fresh PEC evaluations alongside the median ideal-energy error of the PEC-optimized parameters (diamonds), which coincide because PEC execution bias vanishes; the horizontal line marks noisy VQE.}
\label{fig:pec}
\end{figure*}

Applying unencoded PEC cancels execution bias exactly, leaving accuracy governed entirely by learned-state quality at sampling budget $M$ per evaluation (Figure~\ref{fig:pec}). Across 50 random initializations, the median geometry-averaged error drops from $3.49$~mHa at $M=400$ to $2.55$, $1.26$, and $0.78$~mHa at $M=10^3$, $4\times10^3$, and $10^4$, overtaking the unmitigated baseline between $M=4\times10^3$ and $10^4$. At $M=10^4$, the median PEC error ($0.13$--$1.08$~mHa across geometries) beats unmitigated VQE at every bond length, with exact population standard errors of $0.08$--$0.58$~mHa. However, sampling noise during optimization produces a heavy upper tail: $4.0\%$ of the 400 evaluations exceed $10$~mHa, only $87\%$ fall within $\pm1.6$~mHa, and the 10th--90th percentile spread reaches $\sim8$~mHa at $R=0.50$~\AA, reflecting sampled-objective runs that terminate at poor stationary points.

\begin{table}[t]
\caption{Energy estimates at $R=0.74$~\AA\ and $20\times$ nominal rates at the ideal-VQE parameters (800 trajectories or samples in Group A, 2000 in Group B). All errors and standard errors in mHa, relative to $E_{\rm exact}=-1.137284$~Ha. SE: empirical / exact population standard error; ``Pop.\ mean'' is the exact population-mean error.}
\label{tab:ladder}
\label{tab:molecular}
\footnotesize\setlength{\tabcolsep}{3pt}
\begin{ruledtabular}
\begin{tabular}{lrcr}
Protocol & Error & SE (emp./pop.) & Pop.\ mean\\
\hline
\multicolumn{4}{l}{\emph{A. Fixed parameters}}\\
Unencoded & $+38.33$ & 6.45 / 6.94 & $+41.77$\\
Partial QEC ($q_0$) & $+19.36$ & 3.77 / 4.07 & $+20.99$\\
Partial QEC + PEC & $-7.18$ & 8.09 / 8.75 & $0$\\
Full QEC & $0.000$ & 0 / 0.490 & $+0.238$\\
Full QEC + PEC & $-0.634$ & 0 / 0.890 & $0$\\
\multicolumn{4}{l}{\emph{B. Optimization (2000 samples)}}\\
Indep.\ full-QEC opt. & $+1.140$ & 0.806 / 0.361 & $+0.260$\\
Two-phase, QEC & $0.000$ & 0 / 0.363 & $+0.261$\\
Two-phase, PEC & $+0.166$ & 0.760 / 0.592 & $0$
\end{tabular}
\end{ruledtabular}
\end{table}

\begin{figure*}[t]
\centering
\includegraphics[width=\textwidth]{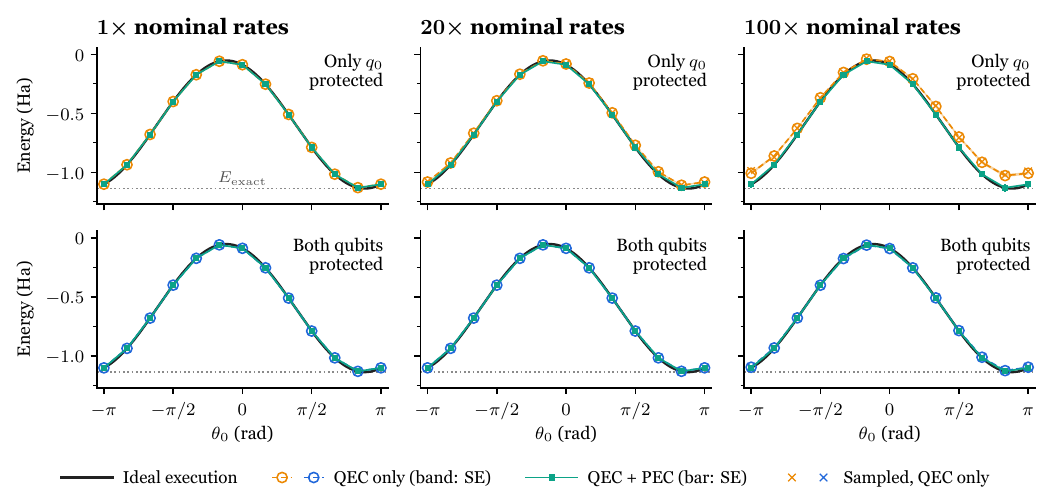}
\caption{Energy versus $\theta_0$ at $R=0.74$~\AA\ with $\theta_{1,2,3}$ frozen at the ideal-VQE values, for $1\times$, $20\times$ and $100\times$ the nominal rates (columns) with only $q_0$ protected (top) and both qubits protected (bottom). Black: ideal execution; dashed with circles: QEC-only trajectory means with their population standard errors (bands); solid with squares: QEC+PEC with population standard errors (bars); crosses: sampled estimates. Dotted line: $E_{\rm exact}$.}
\label{fig:slices}
\label{fig:molecular_landscape}
\end{figure*}

\begin{figure*}[t]
\centering
\includegraphics[width=0.88\textwidth]{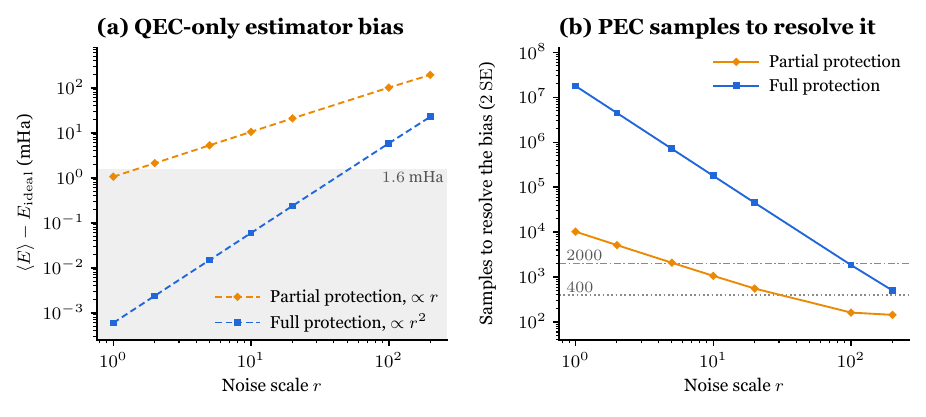}
\caption{Noise scaling at the minimum of the ideal $\theta_0$ slice with the other parameters frozen at the ideal-VQE values. (a) Exact population mean of the QEC-only estimators minus the ideal energy, growing as the first power of the noise scale under partial protection and as the second power under full protection (the exact mean of either QEC+PEC estimator equals the ideal energy at every scale; shaded band: $\pm1.6$~mHa). (b) Number of PEC samples at which the bias in (a) equals two population standard errors; dotted and dash-dotted lines mark 400 and 2000 samples.}
\label{fig:scaling}
\label{fig:molecular_scaling}
\end{figure*}

\textbf{Partial versus full protection.} To compare unencoded, partial ($q_0$ encoded, $q_1$ physical), and full (both qubits encoded) protection in a regime with substantial raw bias, Table~\ref{tab:ladder} evaluates fixed ideal-VQE parameters at $R=0.74$~\AA\ and $20\times$ nominal rates. Unencoded execution yields a signed error of $+38.3\pm6.5$~mHa (population mean $+41.8$~mHa), while partial protection roughly halves this shift to $+19.4\pm3.8$~mHa (population mean $+21.0$~mHa) because two of the four rotations and 12 of the 15 two-qubit CX Pauli pairs still leave uncorrected errors on $q_1$. Under full QEC, all 800 trajectories return the exact reference energy (zero empirical error and SE) because the expected number of failing trajectories is only $\simeq0.3$, whereas the exact population mean is $+0.238$~mHa with population standard error $0.490$~mHa. Across $r\in[1,200]$ (Figures~\ref{fig:slices} and~\ref{fig:scaling}), population-mean biases grow linearly as $r^{0.99}$ under partial protection ($1.06$~mHa at $1\times$ to $194$~mHa at $200\times$) and quadratically as $r^{1.99}$ under full protection ($6.0\times10^{-4}$ to $22.8$~mHa).

\textbf{Mitigation after correction.}\label{sec:mitigation_after_correction} Naively, the squared PEC one-norm overhead suggests that post-correction mitigation is nearly free: at $1\times$, $20\times$, and $100\times$, we obtain $\Gamma^2_P=1.0077$, $1.166$, and $2.231$ under partial protection and $\Gamma^2_Q=1.000004$, $1.0016$, and $1.040$ under full protection. In fact, $\Gamma^2$ does not predict whether mitigation pays off. At $20\times$, the $0.238$~mHa full-protection bias lies $3.7$ times below the $0.890$~mHa population standard error of 800 PEC samples (and roughly half the unmitigated QEC standard error), so resolving it at $2\,\mathrm{SE}$ requires $\approx4.5\times10^4$ samples, whereas partial protection ($+21.0$~mHa bias, $8.7$~mHa SE at 800 samples) needs only $\approx6\times10^2$ samples. Because full-QEC bias scales as $r^2$ while PEC standard error scales roughly linearly in $r$, the required sample count falls from $1.8\times10^7$ at $1\times$ to $5.0\times10^2$ at $200\times$ under full protection, compared with $1.0\times10^4$ down to $1.4\times10^2$ under partial protection [Figure~\ref{fig:scaling}(b)].

Group~B of Table~\ref{tab:ladder} illustrates this rare-branch behavior directly during 2000-sample optimization and evaluation: the independent full-QEC run drew a logical fault (empirical SE $0.81$~mHa versus population $0.36$~mHa; event probability $\approx55\%$) and the two-phase PEC evaluation drew an inverse branch (empirical $0.76$ versus population $0.59$~mHa), whereas the two-phase QEC evaluation drew no faults and thus returned zero empirical SE despite its finite population uncertainty. More broadly, full-QEC+PEC carries a population variance $3.3$ times larger than full QEC alone even though $\Gamma^2_Q=1.0016$. Thus, whether mitigation after correction is worthwhile is governed not by how close $\Gamma^2$ lies to unity, but by whether the residual logical bias exceeds the estimator standard error within an affordable sample budget.

\begin{figure*}[t]
\centering
\includegraphics[width=0.88\textwidth]{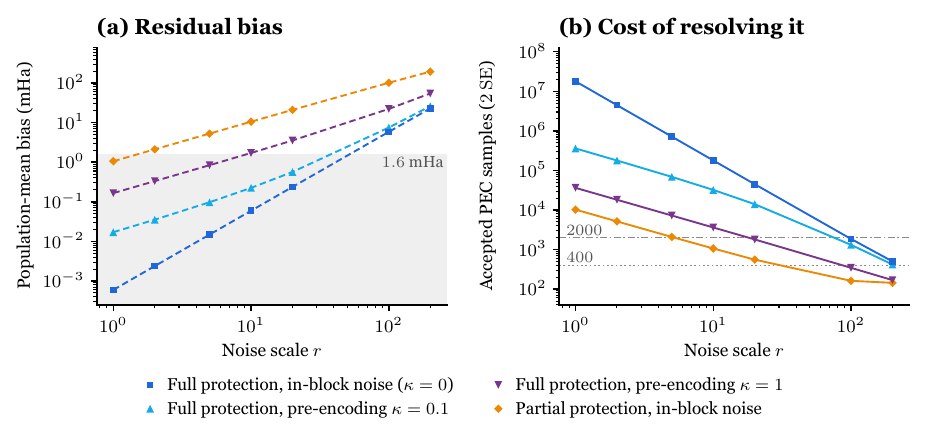}
\caption{Sensitivity to where rotation noise enters. (a) Population-mean bias of the full-protection estimator against the noise scale $r$ for in-block rotation noise ($\kappa=0$) and for pre-encoding injection noise with $\kappa=0.1$ and $1$, with partial protection (in-block) as a reference; the shaded band is $\pm1.6$~mHa. (b) Accepted PEC samples needed to resolve the bias at two population standard errors (dotted and dash-dotted lines: 400 and 2000 samples). Pre-encoding noise makes the full-protection bias first order in $r$.}
\label{fig:preenc}
\end{figure*}

\textbf{Pre-encoding rotation noise.} Because the baseline ladder above assumes in-block rotation noise, ideal recovery, and an exact PEC inverse, we next test each idealization directly. When rotation noise acts on the injected resource state prior to encoding, each encoded rotation acquires an uncorrected logical $Y$ error of probability $\tfrac23\kappa p_1 r$ ($\kappa=1$ matching a nominal one-qubit gate), restoring a first-order scaling in $r$ (Figure~\ref{fig:preenc}). Specifically, the fitted bias exponent drops from $1.99$ (in-block) to $1.39$ ($\kappa=0.1$) and $1.09$ ($\kappa=1$), lifting the $20\times$ full-protection bias from $0.24$~mHa to $0.57$ and $3.5$~mHa, respectively (exceeding chemical accuracy at $\kappa=1$). Simultaneously, the 800-sample PEC standard error rises to $1.2$ and $2.7$~mHa, lowering the $2\,\mathrm{SE}$ sample count from $4.5\times10^4$ (in-block) to $\approx1.4\times10^4$ ($\kappa=0.1$) and $\approx1.8\times10^3$ ($\kappa=1$) accepted samples (postselection across four injections multiplies raw runs by $16$, to $\approx2.9\times10^4$ for $\kappa=1$). Throughout, $\Gamma^2$ remains near unity ($1.0031$ and $1.017$) while PEC population variance stays $2.3$ and $1.8$ times that of full protection alone. Thus, the finding that residual bias sits below PEC noise at affordable budgets is specific to in-block rotation noise; under pre-encoding noise, post-QEC mitigation pays off at $10^3$--$10^4$ accepted samples.

\begin{figure*}[t]
\centering
\includegraphics[width=\textwidth]{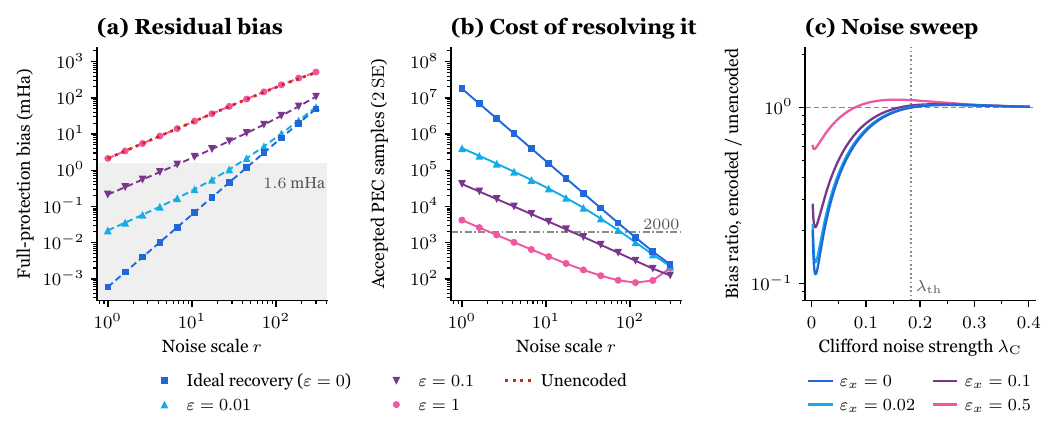}
\caption{Sensitivity to noisy recovery. (a) Population-mean bias of the full-protection estimator against the noise scale for ideal recovery and for first-order logical faults of vulnerability $\varepsilon$ per recovery round (and per logical CX), with the unencoded bias (dotted); shaded: $\pm1.6$~mHa. (b) Accepted PEC samples needed to resolve the bias at two population standard errors (dash-dotted: 2000 samples). (c) Noise-sweep model: ratio of the encoded to the unencoded energy bias at the ideal optimum against $\lamc$ when each recovery round adds a logical depolarizing strength $\varepsilon_x\lamc$ (dotted: decoder fixed point).}
\label{fig:extract}
\end{figure*}

\textbf{Noisy recovery.} Similarly, adding a first-order logical fault of probability $\varepsilon p_1 r$ per encoded qubit and substep (and $\varepsilon p_2 r$ at the logical CX) restores a first-order bias in $r$ and lowers the crossover where encoding stops helping (Figure~\ref{fig:extract}). At $20\times$, the full-protection bias climbs from $0.24$~mHa ($\varepsilon=0$) to $0.66$, $4.5$, and $42$~mHa for $\varepsilon=0.01$, $0.1$, and $1$, against $42$~mHa unencoded: $\varepsilon=0.01$ already triples the residual, $\varepsilon=0.1$ pushes it past chemical accuracy, and by $\varepsilon\simeq1$ (one failing fault location per round) the encoding advantage vanishes, with break-even vulnerability $\varepsilon^\star=1.00$, $0.99$, and $0.98$ at $r=1$, $20$, and $100$. Thus, the $2\,\mathrm{SE}$ PEC sample count drops from $4.5\times10^4$ to $1.4\times10^4$, $2.0\times10^3$, and $2.3\times10^2$ while $\Gamma^2$ rises from $1.0016$ to $1.0039$, $1.025$, and $1.26$. In the noise-sweep model, adding a logical depolarizing strength $\varepsilon_x\lamc$ per recovery round lowers the ideal-optimum crossover from $\lambda_{\mathrm{th}}=0.1835$ to $0.180$, $0.162$, and $0.080$ at $\varepsilon_x=0.02$, $0.1$, and $0.5$ [Figure~\ref{fig:extract}(c)]. We emphasize that these curves quantify sensitivities to first-order recovery faults instead of simulating a specific fault-tolerant gadget, and the trained parameters are not re-optimized under these faults.

\begin{figure*}[t]
\centering
\includegraphics[width=0.88\textwidth]{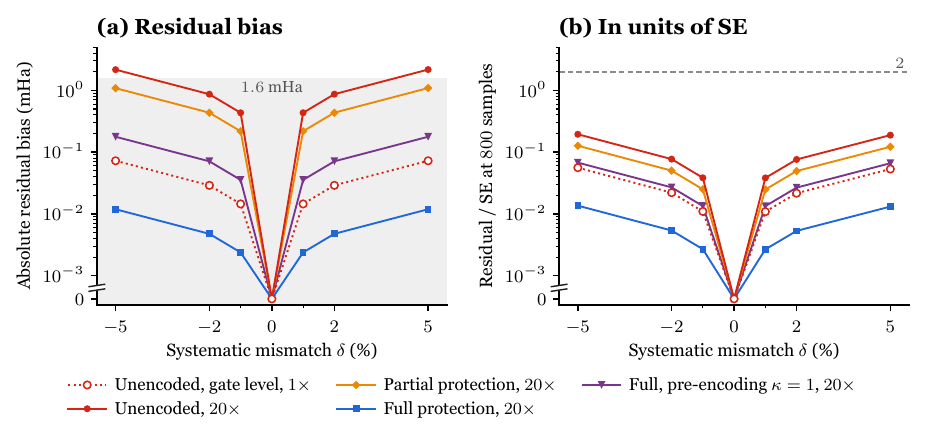}
\caption{Sensitivity of PEC to a mismatched noise model. (a) Absolute residual bias against a systematic relative error of the channel strengths assumed by the PEC inverse (shaded: $\pm1.6$~mHa). (b) Residual bias relative to the population standard error at 800 samples (dashed: 2). Five circuits at the ideal-VQE parameters of the equilibrium geometry; the exact zeros at $\delta=0$ are drawn below the axis break.}
\label{fig:mismatch}
\end{figure*}

\textbf{PEC model mismatch.} Finally, if the PEC inverse misestimates every channel strength by a systematic relative error $\delta$, the residual bias is $-\delta$ times the raw bias to first order, reducing bias by $1/\lvert\delta\rvert$ ($20\times$, $50\times$, and $100\times$ at $\lvert\delta\rvert=5\%$, $2\%$, and $1\%$, verified to within $4\%$; Figure~\ref{fig:mismatch}). At $\delta=5\%$, the residual bias is $0.072$~mHa for nominal unencoded VQE, $2.2$ and $1.1$~mHa for unencoded and partially protected circuits at $20\times$, and $0.012$~mHa for full protection ($0.18$~mHa with pre-encoding noise at $\kappa=1$); independent random errors of $\pm5\%$ per gate reduce these residuals by a further factor of two to four. At 800 samples, every residual stays below $0.2$ population standard errors, so channel mismatch remains subdominant to sampling variance except in the high-raw-bias $20\times$ cases above, where a $5\%$ mismatch leaves a residual near or above chemical accuracy.

\section{Discussion, limitations, and outlook}
\label{sec:limits}

\textbf{Design principles.} Taken together, our analytic and numerical results point to three practical design principles for early fault-tolerant variational algorithms:
\begin{enumerate}
\item \emph{Execution bias drives the robust gain of logical encoding.} Encoding improves variational accuracy through two distinct channels, execution bias (dominant, $\approx90\%$ of the gain at $\lamc=0.05$) and learned-state quality, whose relative weights vary with physical noise. At very low noise both modes hit the same finite-shot floor, near the single-operation fixed point the advantage reverses, and only the execution-bias reduction remains robust across optimizer-tuning protocols.
\item \emph{Optimal concatenation depth is jointly set by noise and budget.} Deeper encoding is not automatically preferable under fixed hardware resources: at low noise and small measurement budgets, the per-evaluation shot reduction outweighs the logical bias suppression. Equations~\eqref{eq:level_rule}--\eqref{eq:break_even} locate the break-even budget within a factor of two to four and identify which error component dominates, while RUS injection shifts the break-even downward by trading postselection loss for time.
\item \emph{Estimator variance, instead of one-norm overhead, governs post-QEC mitigation.} A near-unity squared one-norm $\Gamma^2$ does not imply that PEC after QEC is worthwhile. Exact population moments are required whenever finite ensembles draw few or no rare fault branches, and mitigation after correction pays off only when residual logical bias exceeds the estimator standard error within an affordable sample budget.
\end{enumerate}

\textbf{Scope and limitations.} Because our controlled two-qubit test bed isolates mechanisms at the expense of hardware realism, we summarize explicitly what each modeling assumption controls:
\begin{itemize}
\item \emph{Ideal recovery and ideal logical CX (Sections~\ref{sec:theory} and~\ref{sec:explicit}).} Both the $O(\lamc)\to O(\lamc^2)$ suppression and the $\lamc\simeq0.19$ reversal follow from noiseless syndrome extraction and ideal logical CX. Faulty recovery introduces first-order logical faults per round and lowers the crossover (Section~\ref{sec:pec}, where the benefit of full protection vanishes near one failing fault location per round).
\item \emph{Placement of rotation noise.} Sections~\ref{sec:explicit}--\ref{sec:concat} place injection noise before encoding ($b_{\mathrm{res}}=3.52$~mHa at $\lamnc=0.002$), whereas the baseline ladder of Section~\ref{sec:pec} applies rotation faults inside the block so they are suppressed at single-fault order. Because pre-encoding noise sets a first-order residual floor (Section~\ref{sec:pec}), the $0.24$~mHa full-protection bias represents the optimistic in-block case.
\item \emph{System size and ansatz.} Execution bias grows with circuit depth, so larger active spaces and deeper ans\"atze would amplify both the benefit of encoding and the residual bias after full protection. Moreover, while our logical-level reduction (Appendix~\ref{app:concatenation}) removes the five-physical-qubit block factor and reduces the simulated state from $2^{5n+9}$ to $2^n$ amplitudes for $n$ logical qubits, its classical simulation cost remains exponential in $n$.
\item \emph{Channel knowledge for PEC.} In practice, PEC is limited by noise-characterization error, so the exact-inverse results give an optimistic limit for mitigation; Section~\ref{sec:pec} shows that a few-percent inverse mismatch leaves that same fraction of the raw bias as a residual.
\item \emph{Optimizer specificity.} The learned-state behavior (Section~\ref{sec:explicit}) and approximate $1/K$ scaling (Section~\ref{sec:concat}) are specific to SPSA, and although fixed-budget controls remove the 30-update plateau artifact, the learned-state gain remains sensitive to per-mode step-size tuning.
\end{itemize}

\textbf{Outlook.} The paired error decomposition of Eq.~\eqref{eq:state_execution_error}, the exact population-moment recursion of Appendix~\ref{app:population_moments}, and the fixed-budget level-selection framework apply directly to any logical-level variational model. Three extensions are natural next steps, which we leave for future work: simulating explicit fault-tolerant recovery gadgets, incorporating full spacetime-volume resource accounting, and scaling to larger molecular active spaces. In particular, a compelling next benchmark is LiH in a $(2e,3o)$ active space under parity mapping with two-qubit reduction, corresponding to four logical qubits ($5\cdot4+9=29$ physical qubits at $L=1$), provided its correlation energy causes Hartree--Fock to miss chemical accuracy as in H$_2$; because literal 29-qubit statevector simulation is out of reach, verification at that scale would rely on the Pauli-frame formulation cross-checked here at 19 qubits alongside a fresh ansatz-reachability check. We hope that the paired evaluation protocol and variance-based mitigation criteria developed in this paper provide a practical template for benchmarking variational algorithms as hardware enters the early fault-tolerant regime.

\textbf{Data and code availability.} Every figure and table can be regenerated with a self-contained, reproducible notebook (\colabbutton{\colaburlprimer}{open notebook}) simulating VQE for a two-qubit molecular Hamiltonian (H$_2$/STO-3G by default; LiH or a user-supplied Hamiltonian as options) under unencoded, $[[5,1,3]]$-encoded, and mitigated execution. All seeds ($513+1000k$) and settings are fixed in the notebook and expensive blocks are checkpointed, so all reported numbers are reproduced without further input. A second, independent notebook (\colabbutton{\colaburlcrosscheck}{open cross-check notebook}) reproduces the gate-level cross-check of the logical reduction in Appendix~\ref{app:concatenation}, including the 19-qubit statevector simulation and the 84-cell comparison with the reduced model (roughly 20 minutes at its full profile). The data files used to generate the figures are also archived at \href{https://doi.org/10.5281/zenodo.24983892}{10.5281/zenodo.24983892}.

\begin{acknowledgments}
We thank Fred Chong for helpful early discussions. YG, YL, JC, GL, ZW and JL are supported in part by the University of Pittsburgh, School of Computing and Information, Department of Computer Science, Pitt Cyber, Pitt Momentum fund, PQI Community Collaboration Awards, John C. Mascaro Faculty Scholar in Sustainability, Switzerland NSF award 2000-1-243053, NSF award 2535915, 2610010, DOE Genesis Program, ONR N00014-27-1-2053, Thinking Machines Lab and Cisco Research. This research used resources of the Oak Ridge Leadership Computing Facility, which is a DOE Office of Science User Facility supported under Contract DE-AC05-00OR22725. ZZ acknowledges support from the Horizon Europe programme under grant agreements No. 101113946 (OpenSuperQPlus100) and No. 101135699 (SPINUS), and from the RCF through the Finnish Quantum Flagship (project No. 358878).
VSB acknowledges funding from the National Science Foundation under Award \# 2552449, the NSF Quantum Leap Challenge Institute for Physics and Engineering of Practical Quantum Error Correction (NSF PRACTIQAL).
\end{acknowledgments}

\clearpage
\onecolumngrid
\appendix
\section{Logical channel, objective deformation, and optimization bounds}

\subsection{Ideal five-qubit decoder and logical depolarizing polynomial}
\label{app:decoder}

Modulo phases, the stabilizer group of the $[[5,1,3]]$ code generated by $XZZXI$, $IXZZX$, $XIXZZ$, and $ZXIXZ$ contains 16 elements. A standard syndrome decoder assigns the identity operation to the trivial syndrome and one single-qubit Pauli correction to each of the 15 nonzero syndromes. A physical Pauli fault is logically corrected if and only if its product with the assigned recovery operator belongs to the stabilizer group. Across the $4^5=1024$ five-qubit Pauli strings, the 16 recovery representatives select 16 stabilizer cosets of 16 strings each, giving 256 correctable strings with weight enumerator
\begin{align}
W_{\mathrm{corr}}(z)=1+15z+60z^3+135z^4+45z^5 ~.
\label{eq:weight_enumerator}
\end{align}
Note that no weight-two string is correctable under this distance-3 recovery. Under independent single-qubit depolarizing noise with total nonidentity Pauli probability $p$ per physical qubit, a weight-$w$ string occurs with probability $(p/3)^w(1-p)^{5-w}$, so the total probability of a correctable fault is
\begin{align}
P_{\mathrm{corr}}(p)=(1-p)^5+5p(1-p)^4+60(p/3)^3(1-p)^2+135(p/3)^4(1-p)+45(p/3)^5 ~.
\label{eq:pcorr}
\end{align}
The logical Pauli-error probability is $p_L(p)=1-P_{\mathrm{corr}}(p)$. Direct Pauli-string enumeration verifies Eq.~\eqref{eq:weight_enumerator} and gives the same weight enumerator $30z^2+70z^3+90z^4+66z^5$ for each residual logical Pauli $X_L$, $Y_L$, and $Z_L$. Their probabilities are therefore equal at every $p$, establishing that the recovered logical channel is again isotropic depolarizing. Expanding $1-P_{\mathrm{corr}}(p)$ explicitly gives
\begin{align}
p_L(p)=10p^2-\frac{200}{9}p^3+\frac{160}{9}p^4-\frac{128}{27}p^5 ~.
\label{eq:logical_pauli}
\end{align}
Converting between Pauli error probability $p$ and depolarizing strength $\lambda$ via $p=3\lambda/4$ and $\lambda_L=4p_L/3$ [Eq.~\eqref{eq:noise_conversion}] yields the logical depolarizing polynomial
\begin{align}
\lambda_L(\lambda)
=\frac{15}{2}\lambda^2-\frac{25}{2}\lambda^3
+\frac{15}{2}\lambda^4-\frac32\lambda^5 ~,
\label{eq:logical_poly}
\end{align}
whose leading term gives Eq.~\eqref{eq:leading_logical_noise} in the main text. The nontrivial fixed point $\lambda_L(\lambda_{\mathrm{th}})=\lambda_{\mathrm{th}}$ connected to the low-noise regime is
\begin{align}
p_{\mathrm{th}}=\frac{3-\sqrt6}{4}\simeq0.13763 ~,\qquad
\lambda_{\mathrm{th}}=1-\frac{\sqrt6}{3}\simeq0.18350 ~,
\label{eq:threshold}
\end{align}
which expresses the single-operation break-even point in the two noise conventions of Section~\ref{sec:noise}.

\subsection{Output-channel model of objective deformation and optimal-state shift}
\label{app:output_channels}

To illustrate the leading-order suppression mechanism of Section~\ref{sec:theory} in closed form, we consider an analytic toy model in which independent depolarizing channels $\mathcal D_{\lambda_0}\otimes\mathcal D_{\lambda_1}$ act at the output of the ideal two-qubit ansatz $\rho(\tht)=U(\tht)\ket{00}\bra{00}U^\dagger(\tht)$. Writing $s_j=1-\lambda_j$ for the Pauli attenuation factor on qubit $q_j$, we obtain the following deformed objective for the two-qubit H$_2$ Hamiltonian in Eq.~\eqref{eq:hamiltonian}.

\begin{proposition}[Local depolarizing objective]
\label{prop:local}
For independent output channels $\mathcal D_{\lambda_0}\otimes\mathcal D_{\lambda_1}$,
\begin{align}
E_{s_0,s_1}(\tht)=g_0+s_0g_1\langle ZI\rangle+s_1g_2\langle IZ\rangle+s_0s_1\bigl[g_3\langle ZZ\rangle+g_4\langle XX+YY\rangle\bigr] ~,
\label{eq:two_local}
\end{align}
where the expectations on the right-hand side are evaluated in the ideal state $\rho(\tht)$.
\end{proposition}

\begin{proof}
Transferring $\mathcal D_{\lambda_0}\otimes\mathcal D_{\lambda_1}$ from the state to the observable via the self-adjoint channel map leaves $I$ invariant and multiplies any nonidentity Pauli operator on qubit $j$ by $s_j$. One-body terms $ZI$ and $IZ$ therefore acquire factors $s_0$ and $s_1$, whereas every two-body term acquires $s_0s_1$. Linearity then yields Eq.~\eqref{eq:two_local}.
\end{proof}

Applying the density-matrix channel directly to 100 random two-qubit states reproduces Eq.~\eqref{eq:two_local} to within $3\times10^{-16}$~Ha. For symmetric output noise $\lambda_0=\lambda_1=\lambda$ ($s=1-\lambda$), we group the one- and two-body terms as
\begin{align}
A(\tht)&=g_1\langle ZI\rangle+g_2\langle IZ\rangle ~,\nonumber\\
B(\tht)&=g_3\langle ZZ\rangle+g_4\langle XX+YY\rangle ~,
\end{align}
so that the noisy energy and its exact parameter gradient take the form
\begin{align}
E_s(\tht)&=g_0+sA(\tht)+s^2B(\tht) ~,\label{eq:AB}\\
\nabla E_s(\tht)&=s\nabla A(\tht)+s^2\nabla B(\tht) ~.
\label{eq:gradient_AB}
\end{align}
Because one-body and two-body terms attenuate as $s$ and $s^2$, respectively, depolarizing noise changes their relative weight, rotating the gradient and shifting the variational minimum.

\begin{figure}[tbp]
\centering
\includegraphics[width=0.88\textwidth]{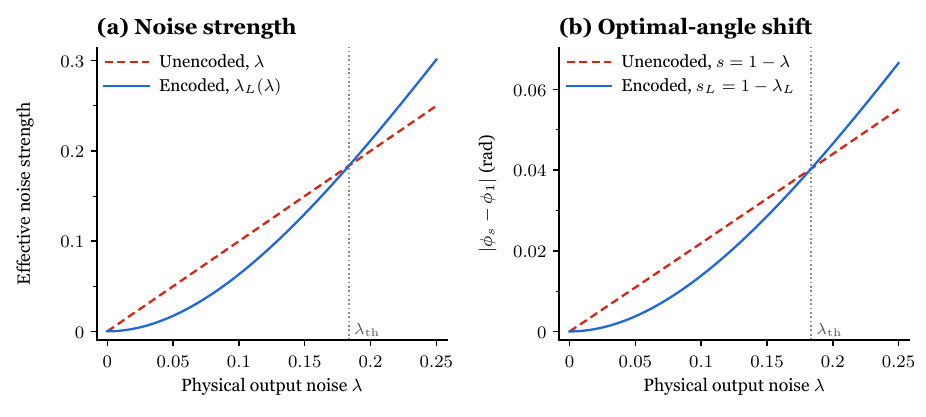}
\caption{Analytic output-channel model. (a) Physical strength $\lambda$ and ideal-recovery logical strength $\lambda_L(\lambda)$ from Eq.~\eqref{eq:logical_poly}. The dotted line marks the single-operation crossing $\lambda_{\mathrm{th}}\simeq0.1835$. (b) Shift of the optimal-state angle, $|\phi_s-\phi_1|$, at $R=0.74$~\AA\ for $s=1-\lambda$ (unencoded) and $s_L=1-\lambda_L$ (encoded). The trained VQE crossover near $\lamc\simeq0.19$ in Section~\ref{sec:explicit} is consistent with this fixed point.}
\label{fig:theory}
\end{figure}

More precisely, Eq.~\eqref{eq:two_local} is equivalent to evaluating an effective parity-preserving Hamiltonian on the ideal ansatz. In the ordered odd-parity basis $(\ket{01},\ket{10})$, where $ZI$, $IZ$, $ZZ$, and $XX+YY$ act as $Z$, $-Z$, $-I$, and $2X$, respectively, the symmetric effective Hamiltonian reduces to
\begin{align}
H_s^{\mathrm{odd}}
=(g_0-s^2g_3)I+s(g_1-g_2)Z+2s^2g_4X ~,
\label{eq:odd}
\end{align}
with lower eigenvalue
\begin{align}
e_-^{\mathrm{odd}}(s)
=g_0-s^2g_3-\sqrt{s^2(g_1-g_2)^2+4s^4g_4^2} ~.
\label{eq:odd_eigenvalue}
\end{align}
The even-parity eigenvalues are $g_0+s^2g_3\pm s(g_1+g_2)$, and throughout the noise range in Figure~\ref{fig:theory} the odd-sector state remains the global minimum at $R=0.74$~\AA\ (by at least $588$~mHa). For $s>0$, the odd-sector effective field points at angle
\begin{align}
\phi_s=\operatorname{atan2}\bigl(2sg_4,g_1-g_2\bigr) ~,
\label{eq:phi}
\end{align}
and minimizing $E_s(\tht)$ selects the state
\begin{align}
\ket{\psi_s}=-\sin\frac{\phi_s}{2}\ket{01}
+\cos\frac{\phi_s}{2}\ket{10} ~,
\label{eq:noisy_optimal_state}
\end{align}
which Eq.~\eqref{eq:ansatz_odd_reachability} realizes at $(\theta_0,\theta_1,\theta_2,\theta_3)=(\phi_s,\pi,0,0)$. At $R=0.74$~\AA, $\phi_1\simeq0.22557$~rad whereas $\phi_{0.95}\simeq0.21464$~rad. Thus, local depolarizing noise shifts the optimal variational parameters even when the ansatz is expressive enough to reach the exact ground state.

From Eq.~\eqref{eq:gradient_AB}, the exact gradient bias at fixed parameters $\tht$ is
\begin{align}
\boldsymbol b_\lambda
\equiv\nabla E_{1-\lambda}-\nabla E_{\mathrm{ideal}}
=-\lambda\nabla A+(-2\lambda+\lambda^2)\nabla B ~,
\label{eq:bias}
\end{align}
which on a domain with $\norm{\nabla A}\leq M_A$ and $\norm{\nabla B}\leq M_B$ ($0\leq\lambda\leq1$) satisfies
\begin{align}
\norm{\boldsymbol b_\lambda}
\leq\lambda M_A+(2\lambda-\lambda^2)M_B ~.
\label{eq:bias_bound}
\end{align}
When both output registers are encoded in $[[5,1,3]]$ blocks with ideal recovery, replacing $\lambda$ by $\lambda_L(\lambda)=\frac{15}{2}\lambda^2+O(\lambda^3)$ from Eq.~\eqref{eq:logical_poly} suppresses both the gradient-bias bound in Eq.~\eqref{eq:bias_bound} and the optimal-angle shift $|\phi_{s_L}-\phi_1|$ from $O(\lambda)$ to $O(\lambda^2)$ in the low-noise limit; ideal recovery reduces both throughout $0<\lambda<\lambda_{\mathrm{th}}$ [Figure~\ref{fig:theory}(b)]. On the other hand, if only $q_0$ is protected (partial QEC), Eq.~\eqref{eq:two_local} has $s_0=1-\lambda_L$ but $s_1=1-\lambda$, so the $IZ$ and two-body terms retain $O(\lambda)$ errors through the unprotected register $q_1$, directly motivating the protection-ladder comparison in Section~\ref{sec:molecular}.

\subsection{Postselected energy expansion, trajectory bound, and SPSA variance}
\label{app:optimization_effects}

We now connect the gate-level expansion in Section~\ref{sec:theory} to postselected state injection, multi-step gradient descent, and finite-shot SPSA updates.

\paragraph{Conditional energy and residual noise.}
Let $\mathcal M_{\tht}$ denote the trace-decreasing completely positive map associated with accepted rotation-state injections acting on input $\rho_{\mathrm{in}}$. With acceptance probability $A_{\mathrm{acc}}(\tht)=\Tr\mathcal M_{\tht}(\rho_{\mathrm{in}})>0$ and unnormalized expectation $F(\tht)=\Tr[H\mathcal M_{\tht}(\rho_{\mathrm{in}})]$, the conditional energy is $E_{\mathrm{acc}}(\tht)=F(\tht)/A_{\mathrm{acc}}(\tht)$, with exact derivative
\begin{align}
\partial_iE_{\mathrm{acc}}
=\frac{\partial_iF-E_{\mathrm{acc}}\partial_iA_{\mathrm{acc}}}{A_{\mathrm{acc}}} ~.
\label{eq:conditional_gradient}
\end{align}
At zero noise, the four-injection circuit has parameter-independent acceptance $A_0=1/16$ and $F_0=A_0E_{\mathrm{ideal}}(\tht)$. Under single-fault correction for all protected Clifford gates and pre-encoding noise $\lamnc$ on the resource states, the numerator and denominator expand at low noise as
\begin{align}
F&=A_0E_{\mathrm{ideal}}+\lamc^2 F_C+\lamnc F_{\mathrm{NC}}+\cdots ~,\nonumber\\
A_{\mathrm{acc}}&=A_0+\lamc^2 A_C+\lamnc A_{\mathrm{NC}}+\cdots ~,
\label{eq:accepted_noise_expansion}
\end{align}
where $F_C, F_{\mathrm{NC}}, A_C, A_{\mathrm{NC}}$ are smooth functions of $\tht$. Expanding $F/A_{\mathrm{acc}}$ yields Eq.~\eqref{eq:leading_energy_noise} of the main text with coefficient functions
\begin{align}
f_Q&=\frac{F_C-E_{\mathrm{ideal}}A_C}{A_0} ~,\nonumber\\
r_Q&=\frac{F_{\mathrm{NC}}-E_{\mathrm{ideal}}A_{\mathrm{NC}}}{A_0} ~.
\label{eq:conditional_noise_coefficients}
\end{align}
On a compact parameter domain where acceptance remains bounded away from zero, the smooth gate dependence and constant $A_0=1/16>0$ allow the expansion to be differentiated without changing its noise orders. Thus, the conditional encoded gradient bias satisfies
\begin{align}
\boldsymbol b_Q=O(\lamc^2)+O(\lamnc) ~,
\label{eq:residual}
\end{align}
whereas the unencoded protocol (with $A_0=1$ and uncorrected single Clifford faults) obeys $\boldsymbol b_U=O(\lamc)+O(\lamnc)$.

\paragraph{Finite-time trajectory bound.}
For exact gradient descent with fixed learning rate $\eta>0$, let $\tht_t$ evolve under the ideal objective $f=E_{\mathrm{ideal}}$ and $\widetilde{\tht}_t$ under the perturbed objective $f+\delta f$, starting from $\widetilde{\tht}_0=\tht_0$. If $\nabla f$ is $L$-Lipschitz and $\norm{\nabla\delta f}\leq b$ on a domain containing both trajectories, the parameter deviation $d_t=\norm{\widetilde{\tht}_t-\tht_t}$ obeys
\begin{align}
d_{t+1}&\leq(1+\eta L)d_t+\eta b ~,\nonumber\\
d_t&\leq\frac{b}{L}\bigl[(1+\eta L)^t-1\bigr] ~,
\label{eq:trajectory_bound}
\end{align}
with limit $d_t\leq\eta tb$ as $L\to0$. For a fixed number of steps, the bound is proportional to $b$ and has leading form $\eta tb$ when $\eta Lt\ll1$. Its protected-Clifford contribution therefore inherits the $O(\lamc)\to O(\lamc^2)$ suppression, while the resource-state contribution remains $O(\lamnc)$.

\paragraph{SPSA bias and variance.}
In the encoded-protocol simulations, exact gradients are replaced by the two-point SPSA estimator in Eq.~\eqref{eq:spsa} with Rademacher perturbation $\boldsymbol\Delta_k\in\{-1,1\}^4$ and step scale $c_k$. For a smooth objective $E(\tht)$ with bounded third derivatives and energy estimates unbiased for $E$, Taylor expansion of the unclipped estimator gives~\cite{Spall_1992}
\begin{align}
\E_{\boldsymbol\Delta,\mathrm{meas}}[\widehat g_i\mid\tht]
=\partial_i E(\tht)+O(c^2) ~,
\label{eq:spsa_bias}
\end{align}
while independent measurement batches at $\tht\pm c\boldsymbol\Delta$ with estimator variances $\sigma_\pm^2$ contribute conditional variance
\begin{align}
\Var_{\mathrm{meas}}(\widehat g_i\mid\tht,\boldsymbol\Delta)
=\frac{\sigma_+^2+\sigma_-^2}{4c^2} ~.
\label{eq:spsa_var}
\end{align}
Conditioned on $N_{\mathrm{acc}}$ accepted shots per basis, $\sigma_\pm^2=O(1/N_{\mathrm{acc}})$, so the measurement contribution to the unclipped gradient variance scales as $O(1/(N_{\mathrm{acc}}c^2))$. This inverse-shot scaling motivates the empirical learned-state error model tested in Section~\ref{sec:concatenation} and Appendix~\ref{app:level_rule}.

\FloatBarrier
\section{Encoded-protocol SPSA runs, statistical contrasts, and state-quality decomposition}
\label{app:state_quality}

\subsection{SPSA optimization settings and stopping criterion}
\label{app:spsa_settings}

At optimization step $k=0,1,\ldots$, we draw a four-component Rademacher perturbation vector $\boldsymbol\Delta_k\in\{-1,1\}^4$ and form the simultaneous perturbation gradient estimate
\begin{align}
\widehat g_{k,i}
=\frac{\widehat E(\tht_k+c_k\boldsymbol\Delta_k)
-\widehat E(\tht_k-c_k\boldsymbol\Delta_k)}{2c_k}\Delta_{k,i} ~,
\label{eq:spsa}
\end{align}
where each energy evaluation $\widehat E$ uses measurements in the $Z$, $X$, and $Y$ bases with 8192 raw shots per basis. Both unencoded and encoded runs share the standard schedules
\begin{align}
a_k=\frac{0.3}{(k+3)^{0.602}} ~,\qquad
c_k=\frac{0.15}{(k+1)^{0.101}} ~,
\label{eq:spsa_schedules}
\end{align}
with componentwise gradient clipping to $[-1,1]$ and parameter update
\begin{align}
\widetilde g_{k,i}&=\min\{1,\max\{-1,\widehat g_{k,i}\}\} ~,\nonumber\\
\tht_{k+1}&=\tht_k-a_k\widetilde{\boldsymbol g}_k ~,
\label{eq:spsa_update}
\end{align}
followed by $2\pi$-periodic wrapping into $[-\pi,\pi]$. All runs start from $\tht_0=(1.2,-1.2,1.2,1.2)$ with 20 paired optimizer seeds ($513+1000k$ for $k=0,\dots,19$) across $\lamc\in\{0.005,0.02,0.05,0.10,0.15,0.20,0.25\}$ at fixed $\lamnc=0.002$.

To terminate training consistently across noise regimes, we monitor the five-update rolling mean of the midpoint of the two perturbed energy estimates after an initial burn-in of 20 updates. A trajectory stops once ten consecutive rolling windows fail to improve upon the best recorded monitor value by at least $5$~mHa, making 30 updates the earliest possible termination. All 280 trajectories satisfied this plateau criterion within at most 50 updates; none ran beyond 50 updates and 192 terminated at the 30-update minimum (mean $31.4$ updates). The plateau rule therefore acts largely as a fixed 30-update budget for this Hamiltonian, which is why Sec.~\ref{sec:explicit} also reports fixed-budget controls.

\subsection{Three-basis energy estimator and statistical contrasts}
\label{app:statistics}
\label{app:provenance}

Each frozen parameter vector $\tht_m$ ($m\in\{U,Q\}$) is independently evaluated under both execution modes. Each execution--parameter combination uses eight replicate runs of 8192 raw shots per measurement basis ($Z$, $X$, and $Y$), totaling 65\,536 raw shots per basis. In the computational ($Z$) basis, $ZI$, $IZ$, and $ZZ$ are estimated jointly from the same bitstrings via the per-shot random variable
\begin{align}
Y_Z=g_1z_0+g_2z_1+g_3z_0z_1 ~,\qquad z_j\in\{-1,1\} ~,
\end{align}
and combined with the separate $X$- and $Y$-basis measurements into the total energy estimator
\begin{align}
\widehat E=g_0+\overline{Y}_Z+g_4\overline{x_0x_1}
+g_4\overline{y_0y_1} ~,
\end{align}
where replicate means are weighted by their accepted-shot counts.

To preserve within-basis covariance among $ZI$, $IZ$, and $ZZ$, bootstrap resampling draws whole 8192-shot replicate records (eight draws with replacement per basis and cell) together with whole-seed resampling across the 20 paired optimizer trajectories at each sampled noise strength. The 2.5th and 97.5th percentiles of 10\,000 hierarchical draws define our primary pointwise 95\% confidence intervals. As a complementary check on seed-to-seed variability across the 20 paired contrasts $D_1,\dots,D_{20}$, we also compute the Student-$t$ interval with 19 degrees of freedom
\begin{align}
\overline D\ \pm\ t_{0.975,19}\frac{s_D}{\sqrt{20}} ~,
\label{eq:t_interval}
\end{align}
with $t_{0.975,19}\simeq2.093$, and report the sign agreement of the individual pairs alongside the intervals.

\subsection{Pathwise cross-execution comparison}
\label{app:execution_contributions}

Whereas Eq.~\eqref{eq:state_execution_error} in the main text decomposes the signed error $E_m(\tht_m)-E_{\mathrm{exact}}=\epsilon_{\mathrm{state}}(\tht_m)+b_m(\tht_m)$ at each fixed parameter vector, one can also connect the two native endpoints $E_U(\tht_U)$ and $E_Q(\tht_Q)$ along a two-step cross-execution path through the intermediate hybrid evaluation $E_Q(\tht_U)$. Defining
\begin{align}
D_{\mathrm{exec}|U}&=E_Q(\tht_U)-E_U(\tht_U)=b_Q(\tht_U)-b_U(\tht_U) ~,\nonumber\\
D_{\mathrm{param}|Q}&=E_Q(\tht_Q)-E_Q(\tht_U)=D_{\mathrm{ideal}}+b_Q(\tht_Q)-b_Q(\tht_U) ~,
\label{eq:decomposition_defs}
\end{align}
gives the exact signed-energy identity
\begin{align}
E_Q(\tht_Q)-E_U(\tht_U)
=D_{\mathrm{exec}|U}+D_{\mathrm{param}|Q} ~.
\label{eq:decomposition}
\end{align}
Here, $D_{\mathrm{exec}|U}$ isolates the effect of switching from unencoded to encoded execution at fixed parameters $\tht_U$, while $D_{\mathrm{param}|Q}$ measures the subsequent change from replacing $\tht_U$ by $\tht_Q$ under encoded evaluation (which combines the ideal-state improvement $D_{\mathrm{ideal}}$ with the parameter dependence of $b_Q$).

\begin{figure}[tbp]
\centering
\includegraphics[width=0.88\textwidth]{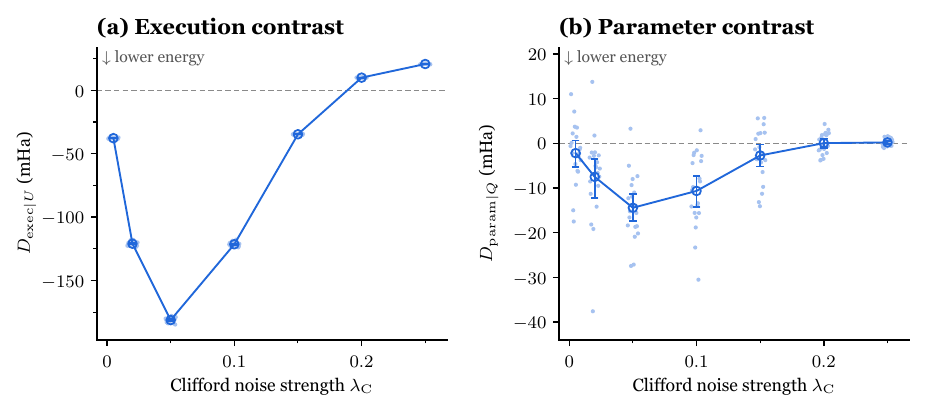}
\caption{Pathwise cross-execution comparison for the H$_2$ benchmark at $R=0.74$~\AA\ and $\lamnc=0.002$. (a) Execution contrast $D_{\mathrm{exec}|U}=E_Q(\tht_U)-E_U(\tht_U)$ at fixed unencoded-trained parameters. (b) Parameter contrast $D_{\mathrm{param}|Q}=E_Q(\tht_Q)-E_Q(\tht_U)$ under encoded evaluation. Large symbols show means over 20 training pairs, and smaller symbols show the individual paired contrasts. Error bars show hierarchical bootstrap 95\% intervals. Negative values indicate a lower energy after changing execution mode in (a) or parameter vector in (b).}
\label{fig:contrasts}
\end{figure}

Figure~\ref{fig:contrasts} plots both steps across $\lamc$. At $\lamc=0.05$, the path through $E_Q(\tht_U)$ partitions the $-195.8$~mHa native contrast (exact conditional means, mean over 20 seeds) into $D_{\mathrm{exec}|U}=-181.3$~mHa and $D_{\mathrm{param}|Q}=-14.4$~mHa, whereas the alternative path through $E_U(\tht_Q)$ gives an execution step of $-187.6$~mHa at $\tht_Q$ and a parameter step of $-8.2$~mHa under $E_U$. The difference between the two paths reflects the variation of execution bias across parameter space, which is why the main text uses the path-independent decomposition of Eq.~\eqref{eq:state_execution_error} as its primary split.

\subsection{Spectral decomposition of ideal-state energy error}

Because the H$_2$ Hamiltonian in Eq.~\eqref{eq:hamiltonian} commutes with parity $ZZ$ and satisfies $g_2=-g_1$, the two even-parity basis states $\ket{00}$ and $\ket{11}$ are degenerate with energy $E_{\mathrm{even}}=g_0+g_3$. In the odd-parity basis $(\ket{01},\ket{10})$, the ideal Hamiltonian block is
\begin{align}
H^{\mathrm{odd}}
=(g_0-g_3)I+(g_1-g_2)Z+2g_4X ~,
\label{eq:ideal_odd_sector}
\end{align}
with eigenvalues
\begin{align}
E_\pm=g_0-g_3\pm\sqrt{(g_1-g_2)^2+4g_4^2} ~,
\label{eq:ideal_sector_spectrum}
\end{align}
where $E_-=E_{\mathrm{exact}}$ is the exact ground-state energy and $\ket{\psi_+}$ is the odd-sector excited eigenstate. Defining the leakage weight into the even-parity sector and the odd-sector excited population of the ideal ansatz state $\ket{\psi(\tht)}$ by
\begin{align}
w_{\mathrm{even}}(\tht)
&=|\langle00|\psi(\tht)\rangle|^2
+|\langle11|\psi(\tht)\rangle|^2 ~,\nonumber\\
w_{\mathrm{odd},+}(\tht)
&=|\langle\psi_+|\psi(\tht)\rangle|^2 ~,
\label{eq:spectral_weights}
\end{align}
resolves the non-negative learned-state energy error $\epsilon_{\mathrm{state}}(\tht)=E_{\mathrm{ideal}}(\tht)-E_{\mathrm{exact}}$ exactly into two spectral contributions:
\begin{align}
\epsilon_{\mathrm{state}}(\tht)
={}&\Delta_{\mathrm{even}}w_{\mathrm{even}}(\tht)
+\Delta_{\mathrm{odd}}w_{\mathrm{odd},+}(\tht) ~,
\label{eq:spectral_state_error}
\end{align}
where $\Delta_{\mathrm{even}}=E_{\mathrm{even}}-E_{\mathrm{exact}}$ and $\Delta_{\mathrm{odd}}=E_+-E_{\mathrm{exact}}$. Reconstructing all 280 ideal ansatz states from the archived frozen parameters reproduces their stored ideal energies and Eq.~\eqref{eq:spectral_state_error} to within $10^{-15}$~Ha.

\begin{table}[htbp]
\caption{Spectral contributions to the ideal-state energy error $\epsilon_{\mathrm{state}}$ at $\lamc=0.05$ and $\lamnc=0.002$ ($R=0.74$~\AA, where $\Delta_{\mathrm{even}}=787.72$~mHa and $\Delta_{\mathrm{odd}}=1620.42$~mHa). Values are means over the 20 paired seeds, in mHa; rows may not sum exactly because of rounding.}
\label{tab:spectral_error}
\begin{ruledtabular}
\begin{tabular}{lrrr}
Contribution&$U$&$Q$&$Q-U$\\
Even sector&$12.77$&$8.16$&$-4.62$\\
Odd excited state&$25.27$&$10.60$&$-14.68$\\
Total&$38.04$&$18.75$&$-19.29$
\end{tabular}
\end{ruledtabular}
\end{table}

Table~\ref{tab:spectral_error} shows that at $\lamc=0.05$, logical encoding reduces the mean odd-sector excited population $w_{\mathrm{odd},+}$ from $0.01559$ to $0.00654$ (lowering the energy error by $14.68$~mHa) and the even-sector leakage weight $w_{\mathrm{even}}$ from $0.01621$ to $0.01035$ (a further $-4.62$~mHa), yielding the net $-19.29$~mHa learned-state improvement ($-19.3$~mHa in Section~\ref{sec:explicit}).

\FloatBarrier
\section{Effective-channel model and level-selection rule for concatenated execution}
\label{app:concatenation}

This appendix specifies the effective-channel model behind Section~\ref{sec:concatenation}, its verification against a gate-level 19-qubit simulation at level one, the fixed-budget sampling protocol, and the semi-empirical break-even rule tested through level three.

\subsection{Nested logical channel and density-matrix reduction}

Because the ideal five-qubit decoder of Appendix~\ref{app:decoder} maps independent physical depolarizing noise of strength $\lambda$ to an isotropic logical depolarizing channel of strength $\lambda_L(\lambda)$ [Eq.~\eqref{eq:logical_poly}], concatenating $L$ ideal levels yields the scalar recursion $\lambda^{(L)}=\lambda_L\circ\cdots\circ\lambda_L(\lamc)$ of Eq.~\eqref{eq:iterated_logical}. Table~\ref{tab:iterated_strengths} lists $\lambda^{(1)}$ and $\lambda^{(2)}$ across the discovery grid, evaluated using the complete degree-5 polynomial at each level. Note that under ideal nested recovery every level shares the single-operation fixed point $\lambda_{\mathrm{th}}\simeq0.1835$ of Eq.~\eqref{eq:threshold}; this is a property of noiseless syndrome extraction rather than a physical multilevel threshold.

\begin{table}[htbp]
\centering
\caption{Logical depolarizing strength of one data block after one and two ideal levels of the $[[5,1,3]]$ code [Eq.~\eqref{eq:iterated_logical}] across the Clifford noise strengths of the discovery grid.}
\label{tab:iterated_strengths}
\begin{tabular}{ccc}
\toprule
$\lamc$ & $\lambda^{(1)}$ & $\lambda^{(2)}$ \\
\midrule
0.005 & $1.86\times10^{-4}$ & $2.59\times10^{-7}$ \\
0.01  & $7.38\times10^{-4}$ & $4.08\times10^{-6}$ \\
0.02  & $2.90\times10^{-3}$ & $6.28\times10^{-5}$ \\
0.05  & $1.72\times10^{-2}$ & $2.16\times10^{-3}$ \\
0.1   & $6.32\times10^{-2}$ & $2.70\times10^{-2}$ \\
\bottomrule
\end{tabular}
\end{table}

In the compiled H$_2$ circuit of Section~\ref{sec:noise}, single-qubit depolarizing channels commute with single-qubit unitaries, so the four protected Clifford operations ($S^\dagger, H, H, S$) surrounding each $R_Z$ injection collapse into one logical depolarizing channel of strength $1-(1-\lambda^{(L)})^4$ per rotation stage, in addition to one channel of strength $\lambda^{(L)}$ after the initial logical $X$. Meanwhile, pre-encoding resource-state noise of strength $\lamnc$ acts before protection and succeeds with postselection probability $1/2$; conditioned on acceptance, it applies $R_z(\theta)$ followed by a level-independent phase flip $Z$ with probability $\lamnc/2$, which the subsequent $H$ and $S$ gates conjugate into a $Y$ error after the completed $R_y(\theta)$ rotation. Consequently, the encoded two-logical-qubit circuit reduces exactly to a $4\times4$ logical density matrix propagated through one initial depolarization, four rotation stages, and one ideal CX, with total four-injection acceptance probability $A_0=1/16$.

\subsection{Consistency check, sampling protocol, and cost proxy}

At $L=1$, the reduced $4\times4$ channel has the same conditional output distribution as the 19-qubit encoded circuit under the stated noise assumptions (this is an exact statement about the compiled circuit and does not depend on the Hamiltonian); unencoded execution is represented by the separate level-zero branch. Sec.~\ref{sec:explicit} therefore evaluates the encoded protocol through this reduction. The reduction is verified against a gate-level simulation of the 19-qubit protocol (two data blocks, a resource block and four syndrome ancillas; ancilla-based stabilizer measurement and table recovery; encoded Cliffords applied as code-space unitaries followed by independent depolarizing noise on the five physical qubits of the block; postselected injection of explicit encoded resource states through a logical CNOT and a logical-$\bar Z$ measurement; ideal logical CX; level one only). At the trajectory level, for 100 sampled fault patterns (1700 recovery rounds, 160 of which left a logical error, and 46 faulty resource states) the final logical state of the $2^{19}$-amplitude statevector simulation equals that of the logical Pauli-frame description to fidelity $1-10^{-12}$, the ancilla-measured syndromes equal the classical ones in every round, and the acceptance of the four injections is exactly $1/16$ in every trajectory. At the statistical level, for the 84 frozen-parameter cells (seven values of $\lamc$ from $0.005$ to $0.25$, two execution modes, two parameter vectors, three seed pairs), $2\times10^5$ physical-fault trajectories per cell reproduce the exact conditional energy of the reduced model with standardized residuals of root mean square $1.04$ and mean $0.00$, 79 of 84 cells within $\pm1.96$ standard errors and all within $\pm3$; the largest deviation is $2.7$~mHa (median standard error $1.1$~mHa), against a mean difference of $77$~mHa between encoded and unencoded energies in the same cells. This tests the collapse of the four Cliffords, the decoder statistics, the treatment of pre-encoding noise and the acceptance factor, but not the shared assumptions of ideal extraction and ideal logical CX, and not concatenated blocks.

\begin{figure}[tbp]
\centering
\includegraphics[width=0.88\textwidth]{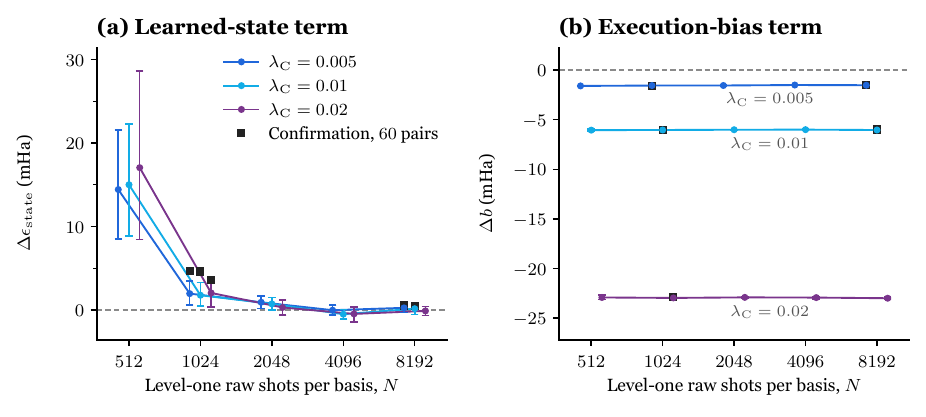}
\caption{Paired differences (level two minus level one) of the two signed components of Eq.~\eqref{eq:state_execution_error} versus the level-one raw-shot anchor $N$ at the three lowest Clifford strengths, overlaid. (a) Ideal energy error of the learned state, $\Delta\epsilon_{\mathrm{state}}$: the three strengths coincide, so the term depends on the budget alone. (b) Execution bias at the learned parameters, $\Delta b$: each strength is flat in $N$, so the term depends on the noise alone. Circles with lines denote 30-pair discovery cells with pointwise 95\% intervals; black squares denote 60-pair confirmation cells. Points are offset slightly in $N$ for visibility.}
\label{fig:concatenation_components}
\end{figure}

During concatenated SPSA training, each basis batch draws an accepted shot count $K\sim\mathrm{Binomial}(N_L,1/16)$ from the raw allocation $N_L$ of level $L$ and then samples $K$ outcomes from the exact conditional distribution, using the SPSA schedules and clipping of Appendix~\ref{app:spsa_settings}. Unlike the Sec.~\ref{sec:explicit} sweep, every trajectory executes a fixed 100 scheduled update attempts so that both levels consume identical scheduled budgets; if any of the six basis batches in an attempt draws $K=0$, the attempt expends its raw shots without moving $\tht_k$, advances the schedule, and is not retried (occurring in $<0.2\%$ of discovery attempts, solely at $N=512$ for $L=2$). Final native and ideal energies at the trained parameters are evaluated from the exact conditional channel means, so the whole-seed bootstrap intervals (5000 resamples over 30 paired seeds in the discovery grid and 60 predeclared paired seeds in the confirmation family) reflect training randomness alone. Discovery cells use pointwise 95\% intervals, whereas the five-cell level-one/level-two confirmation family uses Bonferroni-adjusted 99\% intervals for nominal 95\% family coverage. Figure~\ref{fig:concatenation_components} displays the resulting learned-state and execution-bias differences across the three lowest noise strengths.

As defined in Section~\ref{sec:concatenation}, each raw shot is weighted by the encoded-block width $c_L=3\times5^L$, giving $N_2=\lfloor N/5\rfloor$ at budget anchor $N$. Because this proxy omits syndrome ancillas, nested recovery depth, and gate durations (while holding $\lamnc=0.002$ fixed), any larger per-level overhead ratio $c_2/c_1>5$ would further reduce $N_2$ and widen the regime favoring level one.

\subsection{Semi-empirical level-selection rule and level-three test}
\label{app:level_rule}

Figure~\ref{fig:concatenation_components} shows that for $\lamc\le0.02$ the two signed error components separate cleanly. At the exact ground-state parameters $\tht^\star$, the execution bias is approximately linear in the logical block error rate,
\begin{align}
b(L)\simeq b_{\mathrm{res}}+A\,\lambda^{(L)} ~,
\label{eq:rule_bias}
\end{align}
with resource-noise floor $b_{\mathrm{res}}=3.52$~mHa and slope $A=7.61$~Ha. Meanwhile, across the 30 level-one and level-two discovery cells with $\lamc\le0.02$, the mean ideal-state error $\epsilon_{\mathrm{state}}$ depends primarily on the expected accepted shots per basis $K=N_L/16$ (with no resolved dependence on level or $\lamc$ at equal $K$). Motivated by Eq.~\eqref{eq:spsa_var}, we fit
\begin{align}
\epsilon_{\mathrm{state}}(K)\simeq e_0+\frac{C}{K} ~,
\label{eq:rule_state}
\end{align}
obtaining $e_0=0.18\pm0.79$~mHa and $C=107\pm14$~mHa (RMS residual $1.75$~mHa over the ten distinct values of $K$; free-exponent fit $\alpha=2.65\pm0.42$, so the $1/K$ form is only an approximation: the learned-state error falls faster than $1/K$ over the tested range).

Combining Eqs.~\eqref{eq:rule_bias} and \eqref{eq:rule_state} with $K=N_L/16$ ($N_L=N\,5^{1-L}$) yields Eqs.~\eqref{eq:level_rule}--\eqref{eq:break_even} of Section~\ref{sec:concatenation}, valid for $\lambda^{(L)}\lesssim10^{-2}$ and $K\ge5$. Table~\ref{tab:level_rule_check} compares these zero-refit predictions against the seven fresh-seed confirmation cells. Two of the seven predictions fall inside their intervals and the signs agree in five; the two sign disagreements are $(\lamc,N)=(0.01,1024)$, where the observed difference is unresolved, and $(0.05,2048)$. Extrapolating to $L=3$ ($N_3=\lfloor N/25\rfloor$, $c_3=375$) predicts $N^\star_2\simeq2.1\times10^3$ at $\lamc=0.05$. In an $L=2$ versus $L=3$ discovery grid ($\lamc\in\{0.02,0.05,0.1\}$, $N\in\{1024,2048,4096,8192\}$, 30 pairs per cell) the predicted sign matches the observed one in 11 of 12 cells, the exception being $(0.05,2048)$; log-linear interpolation places the crossing at $\lamc=0.05$ near $1.8\times10^3$, between the $N=1024$ cell ($K=2.6$ accepted shots, outside the validity range $K\ge5$) and the $N=2048$ cell. Level three is never preferred at $\lamc=0.02$ up to $N=8192$ and always preferred at $\lamc=0.1$ for $N\ge1024$.

\begin{table}[htbp]
\centering
\caption{Signed final-energy error difference between adjacent concatenation levels predicted by Eq.~\eqref{eq:level_rule} with the constants of Eqs.~\eqref{eq:rule_bias}--\eqref{eq:rule_state} (fixed without refitting), compared against fresh-seed confirmation cells (in mHa). Brackets give Bonferroni-adjusted 99\% intervals for the five level-one/level-two cells (60 pairs each) and 95\% bootstrap intervals for the two level-two/level-three cells (30 pairs each).}
\label{tab:level_rule_check}
\setlength{\tabcolsep}{3.5pt}
\footnotesize
\begin{tabular}{ccccc}
\toprule
$\lamc$ & $N$ & Levels & Predicted & Observed \\
\midrule
0.005 & 1024 & $2-1$ & $+5.29$ & $+3.10$ $[+1.11,+5.62]$ \\
0.005 & 8192 & $2-1$ & $-0.58$ & $-0.99$ $[-1.52,-0.40]$ \\
0.01  & 1024 & $2-1$ & $+1.12$ & $-1.44$ $[-3.36,+0.93]$ \\
0.01  & 8192 & $2-1$ & $-4.75$ & $-5.50$ $[-6.20,-4.80]$ \\
0.02  & 1024 & $2-1$ & $-14.90$ & $-19.32$ $[-21.29,-17.19]$ \\
0.05  & 2048 & $3-2$ & $+0.55$ & $-10.45$ $[-13.12,-7.69]$ \\
0.05  & 4096 & $3-2$ & $-7.83$ & $-11.45$ $[-13.64,-9.07]$ \\
\bottomrule
\end{tabular}
\end{table}

\FloatBarrier
\section{Molecular protection-ladder model, quasiprobability inverses, and population moments}
\label{app:molecular_methods}

\subsection{Noise placement, trajectory protocol, and finite-sample fault counts}
\label{app:molecular_noise}
\label{app:residual_faults}

The nominal rates use the H2-1 gate-error metrics in Quantinuum's Machine Specification table, accessed on December 7, 2026: $r_1=4.7\times10^{-5}$ (uncertainty $1.2\times10^{-5}$) for one-qubit gates and $r_2=1.2\times10^{-3}$ (uncertainty $7.4\times10^{-5}$) for two-qubit gates~\footnote{Quantinuum, ``Performance Validation,'' Machine Specification, \url{https://docs.quantinuum.com/systems/user_guide/hardware_user_guide/performance_validation.html}.}. These reported metrics are total infidelities, the randomized-benchmarking infidelity plus the leakage error per gate; here we use their values as average-infidelity targets for effective trace-preserving depolarizing channels. The relation $r=pd/(d+1)$ in dimension $d$ then gives the nominal total nonidentity Pauli probabilities
\begin{align}
p_1=\tfrac32r_1=7.05\times10^{-5} ~,\qquad
p_2=\tfrac54r_2=1.5\times10^{-3} ~,
\label{eq:nominal_rates}
\end{align}
which are scaled by a common multiplier $r\in[1,200]$ across the protection-ladder experiments. The one-qubit value carries a relative uncertainty of $26\%$ and the two-qubit value of $6\%$; since the full-protection bias scales as $p_1^2$, the quoted $20\times$ biases carry an uncertainty of roughly $50\%$ from this source alone, and the conclusions rest on the bias lying below the PEC standard error, not on its exact value. Fixed-parameter evaluations use one ideal-VQE parameter vector, a point of the three-parameter family of vectors that reach the exact ground state; over twelve other points of this family the $20\times$ biases and standard errors vary by $\pm3\%$ (unencoded), $\pm8\%$ (partial), $\pm7\%$ (full) and $\pm4\%$ (PEC standard error), which does not affect any conclusion. State preparation (including the initial gate $X_0$), measurement, and memory operations are ideal throughout.

Ideal and unencoded noisy VQE use density-matrix propagation and COBYLA optimization~\cite{Powell_1994} (at most 300 evaluations), placing a one-qubit depolarizing channel of probability $p_1$ after each of the four $R_y$ gates and a two-qubit channel of probability $p_2$ after the CX gate. Unencoded PEC propagates each forward noise channel deterministically on the density matrix and samples the gate-wise inverse quasiprobability representation derived in Appendix~\ref{app:pec} below. The estimator adds the identity term $g_0$ analytically and sign-weights only the traceless part of the Hamiltonian:
\begin{align}
\widehat E_{\mathrm{PEC}}=g_0+\frac1N\sum_{k=1}^N w_k\bigl[\Tr(H\sigma_k)-g_0\bigr] ~,
\label{eq:pec_estimator}
\end{align}
where $\sigma_k$ and $w_k$ are the normalized output density matrix and signed weight of sample $k$. In the trajectory samplers below, $\sigma_k=\ket{\psi_k}\bra{\psi_k}$ is pure. Unencoded PEC trains with $M\in\{400,10^3,4\times10^3,10^4\}$ samples per energy evaluation and the same 300-evaluation COBYLA budget from 50 shared random initial parameter sets, then evaluates each frozen optimized parameter set with $10^4$ fresh samples. Section~\ref{sec:molecular} reports medians and the 10th to 90th percentiles over the 50 sets because a small fraction of trajectories stops at a suboptimal stationary point of the sampled objective ($4.0\%$ of evaluations at $M=10^4$ exceed $10$~mHa), whereas ideal COBYLA, starting from the same 50 sets, reaches $E_{\mathrm{exact}}$ to within $3\times10^{-5}$~mHa at every geometry.

Partial QEC encodes $q_0$ in a $[[5,1,3]]$ block while leaving $q_1$ physical; full QEC encodes both qubits in separate blocks. Both are simulated via pure-state Monte Carlo trajectories. Each rotation $R_y=SHR_zHS^\dagger$ comprises five substeps, with independent physical Pauli errors of probability $p_1$ (and $p_{\mathrm{rot}}=p_1$ at the rotation substep) applied to every physical qubit of the register after each substep, followed by ideal syndrome recovery on encoded blocks. Thus, unlike the explicit 19-qubit circuit where $\lamnc$ acts before encoding, rotation faults here occur inside the code block and are correctable at single-fault order. After the ideal logical CX, a random nonidentity two-qubit Pauli fault occurs with probability $p_2$ on one physical qubit in each register, followed by ideal recovery on encoded blocks. Under full QEC, every such fault has weight at most one per block and is corrected exactly (verified across all 375 Pauli-pair and location combinations). Under partial QEC, the $q_0$ fault is corrected while 12 of the 15 nonidentity Pauli pairs leave a uniform Pauli error on the physical qubit $q_1$, inducing an effective one-qubit depolarizing channel of total probability $4p_2/5$ on $q_1$.

In the full-QEC trajectory model, a logical failure requires at least two physical errors within the same five-qubit block during a single substep. At $20\times$ the nominal rates ($p_1=1.41\times10^{-3}$), Eq.~\eqref{eq:logical_pauli} gives $p_L\simeq2.0\times10^{-5}$ per substep, or $1-(1-p_L)^{20}\simeq4.0\times10^{-4}$ across the 20 rotation substeps of the circuit. The expected number of failing trajectories is therefore $\simeq0.3$ in an 800-trajectory run and $\simeq0.8$ in a 2000-trajectory run (rising to $\simeq3.9$ and $\simeq15$ in 400 trajectories at $100\times$ and $200\times$). Consequently, finite full-QEC runs at $20\times$ often sample zero logical faults (with probability $\approx73\%$ in 800 trajectories) and then return an empirical standard error of zero, motivating the exact population-moment calculation below.

In Table~\ref{tab:molecular}, Group A uses 800 trajectories or quasiprobability samples per estimate, while each energy-slice point in Figure~\ref{fig:molecular_landscape} uses 400; Figure~\ref{fig:molecular_scaling} shows the exact population means of the same estimators at $\theta^\ast$ and the sample counts implied by their population standard errors. In Group B, the independent full-QEC optimization trains with 300 trajectories per objective evaluation (at most 60 COBYLA evaluations) and evaluates the resulting parameters with 2000 fresh trajectories; the two-phase calculation trains with 500 trajectories per evaluation (at most 120 COBYLA evaluations) and evaluates the frozen phase-1 parameters with 2000 fresh QEC trajectories in phase 1 and 2000 PEC samples in phase 2. Empirical uncertainties reported in Section~\ref{sec:molecular} are standard errors of the saved trajectory or signed-sample means.

\subsection{Depolarizing inverses and nominal PEC sampling multipliers}
\label{app:pec}
\label{app:pec_multipliers}

For an $n$-qubit depolarizing channel $\mathcal D_\lambda(\rho)=(1-\lambda)\rho+\lambda\mathcal T(\rho)$ with $\mathcal T(\rho)=\Tr(\rho)I/d=d^{-2}\sum_P P\rho P$ ($d=2^n$ and $0\leq\lambda<1$), the linear inverse map is
\begin{align}
\mathcal D_\lambda^{-1}
=\frac{1}{1-\lambda}\mathcal I
-\frac{\lambda}{1-\lambda}\mathcal T ~,
\end{align}
which expands in the $d^2$-element Pauli basis with quasiprobability coefficients
\begin{align}
q_I=\frac{1-\lambda/d^2}{1-\lambda} ~,\qquad
q_{P\ne I}=-\frac{\lambda}{d^2(1-\lambda)} ~,
\end{align}
and one-norm $\gamma_n(\lambda)=\sum_P|q_P|=[1+(1-2/d^2)\lambda]/(1-\lambda)$. Expressing $\gamma_n$ in terms of the total nonidentity Pauli probability $p=(1-d^{-2})\lambda$ [Eq.~\eqref{eq:noise_conversion}] for $n=1,2$ gives
\begin{align}
\gamma_1(p)&=\frac{3+2p}{3-4p} ~,\qquad
\gamma_2(p)=\frac{15+14p}{15-16p} ~.
\label{eq:pec_gamma}
\end{align}
For the unencoded circuit (four $R_y$ gates and one CX), the product of gate one-norms is
\begin{align}
\Gamma_U=\gamma_1(p_1)^4\gamma_2(p_2) ~.
\label{eq:pec_circuit}
\end{align}

Because single-qubit depolarizing channels commute with single-qubit unitaries and compose by multiplying their Pauli attenuation factors $1-\frac43p_j$, a sequence of independent one-qubit channels has a combined Pauli error probability
\begin{align}
p_{\mathrm{comb}}
=\frac34\left[1-\prod_j\left(1-\frac43p_j\right)\right] ~.
\label{eq:pcomb}
\end{align}
Applying Eq.~\eqref{eq:pcomb} to the five recovered substeps of an encoded $R_y$ rotation yields the exact composite logical rotation error rate
\begin{align}
p^{R_y}_L=\frac34\Bigl[1-\bigl(1-\tfrac43p_L(p_1)\bigr)^4\bigl(1-\tfrac43p_L(p_{\mathrm{rot}})\bigr)\Bigr] ~,
\label{eq:ry_composition}
\end{align}
with $p_L(p)$ given by Eq.~\eqref{eq:logical_pauli}, whereas an unprotected rotation has error rate $p^{R_y}_{\mathrm{phys}}$, obtained by replacing $p_L(p)$ with $p$. Encoded PEC inverts this composite channel after each rotation and, under partial protection, also inverts the residual $4p_2/5$ channel on $q_1$ after the CX, yielding the circuit one-norms
\begin{align}
\Gamma_Q&=\gamma_1\bigl(p^{R_y}_L\bigr)^4 ~,\label{eq:pec_full}\\
\Gamma_P&=\gamma_1\bigl(p^{R_y}_L\bigr)^2\gamma_1\bigl(p^{R_y}_{\mathrm{phys}}\bigr)^2\gamma_1\bigl(\tfrac45p_2\bigr) ~,
\label{eq:pec_partial}
\end{align}
which evaluate to the nominal multipliers quoted in Section~\ref{sec:mitigation_after_correction}.

\emph{Pre-encoding rotation noise.} The sensitivity analysis of Section~\ref{sec:molecular} adds, after each rotation of an encoded qubit, a logical $Y$ error of probability $q_Y=\tfrac23\kappa\,p_1 r$ (a physical Pauli error of probability $\kappa p_1 r$ on the injected resource state, converted with the depolarizing-to-phase-flip rule of Appendix~C) that no code distance suppresses. The composite single-qubit channel after a rotation is then a Pauli channel with transfer eigenvalues $\lambda_I=1$, $\lambda_X=\lambda_Z=a(1-2q_Y)$ and $\lambda_Y=a$, where $a=1-\tfrac43 p^{R_y}_L$, and its inverse has quasiprobabilities $q_Q=\tfrac14\sum_P s(P,Q)/\lambda_P$, with $s(P,Q)=+1$ if the Paulis $P$ and $Q$ commute and $-1$ otherwise. PEC with this inverse leaves the exact population mean equal to the ideal energy (verified to $10^{-9}$~Ha), and the moment recursion of Appendix~D3 supplies the population variance.

\emph{Noisy recovery and PEC mismatch.} The noisy-recovery sensitivity adds to every substep of an encoded qubit an isotropic logical Pauli error of probability $\varepsilon p_1 r$ (combined with $p_L(p_1 r)$ as independent errors, which enters the composite rotation channel of Eq.~\eqref{eq:ry_composition} through the per-substep probability), and, under full protection, a uniform two-qubit logical Pauli error of probability $\varepsilon p_2 r$ after the logical CX. In the noise-sweep model each recovery round adds a logical depolarizing strength $\varepsilon_x\lamc$ to $\lambda^{(1)}$ (level one only). PEC with the exact composite channel stays unbiased (verified to $10^{-9}$~Ha). For the mismatch study the PEC inverse is built for channel strengths multiplied by $1+\delta$ (systematically, or by an independent factor $1+\delta u$, $u\sim U(-1,1)$, per PEC step) while the forward noise is unchanged; to first order the composite of the forward channel and the mismatched inverse is a depolarizing channel of strength $-\delta$ times the forward strength, so the residual bias is $-\delta$ times the raw bias, as the exact moments confirm to within 4\%.

\subsection{Exact population moments of the trajectory and PEC estimators}
\label{app:population_moments}

At the logical two-qubit level, each sampled branch occurs with probability $\Pi$, carries signed weight $w$ ($w=1$ for QEC-only trajectories, or the product of $\mathrm{sign}[q(P)]\,\gamma$ across inverse steps for PEC), and prepares a normalized state $\sigma$. It contributes $X=w[\Tr(H\sigma)-g_0]$ to Eq.~\eqref{eq:pec_estimator}. The state is pure for the trajectory samplers and generally mixed for unencoded PEC, which averages its forward noise deterministically. To obtain the exact population mean and variance of $X$ without enumerating branches, we propagate the first- and second-moment operators
\begin{align}
\rho_1=\sum_{\mathrm{branches}}\Pi\,w\,\sigma ~,\qquad
\rho_2=\sum_{\mathrm{branches}}\Pi\,w^2\,\sigma\otimes\sigma ~,
\label{eq:moment_operators}
\end{align}
through the circuit step by step:
\begin{enumerate}
\item An ideal unitary $U$ maps $\rho_1\to U\rho_1U^\dagger$ and $\rho_2\to(U\otimes U)\rho_2(U\otimes U)^\dagger$.
\item A sampled forward Pauli channel in a trajectory maps $\rho_1\to\sum_P\pi(P)P\rho_1P$ and $\rho_2\to\sum_P\pi(P)(P\otimes P)\rho_2(P\otimes P)$ because both copies share the same sampled fault.
\item A deterministic forward channel $\mathcal E$ in the unencoded density-matrix sampler maps $\rho_1\to\mathcal E(\rho_1)$ and $\rho_2\to(\mathcal E\otimes\mathcal E)(\rho_2)$. For a Pauli channel, the latter is $\sum_{P,Q}\pi(P)\pi(Q)(P\otimes Q)\rho_2(P\otimes Q)$.
\item A PEC inverse step with quasiprobabilities $q(P)$ and one-norm $\gamma=\sum_P|q(P)|$ maps $\rho_1\to\sum_Pq(P)P\rho_1P$ and $\rho_2\to\sum_P|q(P)|\gamma\,(P\otimes P)\rho_2(P\otimes P)$.
\end{enumerate}
Note that the five forward substep channels of each rotation must be propagated at their actual substeps: although collapsing them after the rotation via Eq.~\eqref{eq:ry_composition} leaves the first moment $\rho_1$ unchanged, a Pauli flip before versus after the non-Clifford $R_z(\theta)$ gate produces different pure states and alters the second moment $\rho_2$.

With $h=H-g_0I$, the exact single-sample mean and variance are
\begin{align}
\E[X]=\Tr(h\rho_1) ~,\qquad
\Var(X)=\Tr\bigl[(h\otimes h)\rho_2\bigr]-\E[X]^2 ~,
\label{eq:population_moments}
\end{align}
and the exact population standard error of an $N$-sample average is $\sqrt{\Var(X)/N}$. When the PEC inverse channels match the forward composition, $\E[X]+g_0$ equals $E_{\mathrm{ideal}}(\tht)$ to within $10^{-12}$~Ha. For unencoded PEC, independent enumeration of all 4096 inverse-Pauli branches reproduces the moment calculation and gives a population standard error of $0.38$~mHa for the $10^4$-sample equilibrium evaluation at the ideal-VQE parameters; for full-QEC+PEC, these moments supply the population standard errors reported in Table~\ref{tab:molecular} whenever zero fault or inverse branches are drawn.

\clearpage
\twocolumngrid
\bibliographystyle{apsrev4-2}
\bibliography{fasq_rewritten}
\end{document}